\pdfoutput=1
\documentclass[journal]{IEEEtran}
\usepackage{cite}
\usepackage{amsmath,amssymb,amsfonts}
\usepackage{amsthm}
\usepackage{algorithm}
\usepackage{algorithmic}
\usepackage{graphicx}
\usepackage{textcomp}
\usepackage{xcolor}
\usepackage{booktabs}
\usepackage{array}
\usepackage{url}
\usepackage{tikz}
\usetikzlibrary{positioning,arrows.meta,calc,shapes.geometric,shapes.misc,backgrounds,fit,decorations.markings}
\usepackage{xurl}
\usepackage{hyperref} 
\usepackage{cleveref}
\hypersetup{hidelinks}

\newtheorem{theorem}{Theorem}
\newtheorem{proposition}{Proposition}
\newtheorem{definition}{Definition}

\definecolor{pcorBlue}{RGB}{38,105,190}
\definecolor{pcorCyan}{RGB}{0,170,190}
\definecolor{pcorOrange}{RGB}{230,125,30}
\definecolor{pcorRed}{RGB}{200,45,45}
\definecolor{pcorGreen}{RGB}{50,150,90}
\definecolor{pcorGray}{RGB}{90,90,90}

\begin{document}

\markboth{Preprint submitted to IEEE}{Gayan \MakeLowercase{\textit{et al.}}: Predictive Collective-Aware Orbital Routing}

\title{PCOR: Predictive Collective-Aware Orbital Routing for Space-Based AI Compute Clusters}

\author{Samiru~Gayan,
        Hazer~Inaltekin,
        Chanula~Luckshan,
        Vinay~Mohan,
        and~Wonjae~Shin%
\thanks{This work has been submitted to the IEEE for possible publication. Copyright may be transferred without notice, after which this version may no longer be accessible.}%
\thanks{S.~Gayan and C.~Luckshan are with the Department of Electronic and Telecommunication Engineering, University of Moratuwa, Katubedda 10400, Sri Lanka.}%
\thanks{H.~Inaltekin is with the School of Engineering, Macquarie University, North Ryde, NSW 2109, Australia.}%
\thanks{V.~Mohan and W.~Shin are with the School of Electrical Engineering, Korea University, Seoul 02841, South Korea.}%
\thanks{Corresponding author: Wonjae Shin (e-mail: wjshin@korea.ac.kr).}}

\maketitle

\begin{abstract}
Clusters of low Earth orbit (LEO) satellites with artificial intelligence (AI) accelerators and free-space optical (FSO) links are being explored as space-based AI data centers. In the absence of failures, inter-satellite connectivity remains fixed, while orbital motion causes predictable variations in link distances and capacities. Training traffic is dominated by synchronous all-reduce, which sums the satellites' gradients and returns the sum to all. A single radiation-induced satellite failure can interrupt the all-reduce operation. We propose \emph{Predictive Collective-Aware Orbital Routing} (PCOR) to accelerate all-reduce and recover quickly from failures. On the ground, PCOR precomputes time-indexed unicast tables with node-disjoint backup paths, all-reduce rings from edge-disjoint spanning trees, backup rings for up to two failed satellites, and a schedule of high-bandwidth periods. On board, every routing decision is a table lookup. We prove that a ring built from a maximum spanning tree attains the largest bottleneck bandwidth of any ring. In simulations of an 81-satellite cluster training a 70-billion-parameter model, adaptively splitting the gradient across two or three edge-disjoint trees makes all-reduce 1.95 times faster than a single per-snapshot ring. Recomputing a single ring at every snapshot shortens the mean all-reduce time by 7.1\% relative to the best fixed ring, and deferring all-reduce to high-bandwidth periods shortens it by a further 9.9\%, excluding waiting time. Both gains vanish once bottleneck links reach the transceiver rate limit. Backup rings take over within 0.4~s of a failure, raising seven-day training throughput by 5.2\% over per-snapshot rings that wait for the reboot. With three node-disjoint paths, at least one route between the source and destination remains available if up to two intermediate satellites fail.
\end{abstract}

\begin{IEEEkeywords}
Space-based computing, low Earth orbit (LEO), inter-satellite links (ISL), free-space optical (FSO) communication, distributed machine learning.
\end{IEEEkeywords}

\section{Introduction}
\label{sec:introduction}
Artificial intelligence (AI) is pushing terrestrial data centers toward their physical limits. Training a single frontier AI model can consume tens of gigawatt-hours of electricity and millions of liters of cooling water, and next-generation AI systems are expected to require multi-gigawatt facilities~\cite{spacebased2025}. Building such facilities on Earth is becoming difficult because of limited power, cooling, and land, as well as long permitting times. This has renewed interest in an alternative: placing AI data centers in space.

Space offers several advantages for large-scale AI computing: abundant solar energy, radiative cooling, and room to grow without land constraints \cite{spacebased2025,ascend2024}. Industry has begun moving in this direction. Google's Project Suncatcher studies solar-powered Tensor Processing Unit (TPU) clusters in low Earth orbit (LEO) for AI training~\cite{spacebased2025}. Starcloud has launched an orbital compute demonstrator with an NVIDIA H100 and plans larger GPU clusters~\cite{starcloud2025}. Kepler Communications operates an orbital GPU cluster~\cite{kepler2026}, and the European ASCEND initiative is studying orbital data-center architectures~\cite{ascend2024}. A common design is emerging: closely spaced satellite clusters connected by high-speed free-space optical (FSO) inter-satellite links.

Networking such clusters differs from networking a terrestrial data center. The satellite topology follows orbital mechanics and can be predicted with high accuracy. The link capacities, however, are not constant. As the satellites move along their relative orbits, the distances between them change, and so does the capacity of each FSO link. The main traffic is also different. Distributed AI training is dominated by synchronous collective communication, in particular ring all-reduce for gradient aggregation \cite{patarasuk2009,nccl2024}, and the slowest link in the ring sets the speed of the whole operation.

Reliability is a further challenge. Space radiation can cause single-event functional interrupts (SEFIs) that take a satellite offline for several minutes \cite{spacebased2025}. In synchronous collective communication, one failed participant stops the whole operation. Conventional routing protocols recover from failures by re-convergence, which takes milliseconds to seconds. This is long compared with the microsecond-scale propagation delays between neighbouring satellites, and it requires on-board computation and message exchange.

These features lead to a routing problem that does not fit existing classes of network algorithms. The network is deterministic but time-varying. The traffic is collective rather than unicast. Failures are random, but their statistics are known. Recovery should be immediate, not reactive. This paper addresses this problem. It raises questions that existing methods do not answer: which ring maximizes the all-reduce bandwidth when every link capacity changes with orbital phase, how all satellites can agree on a new ring within a fraction of a second without on-board graph computation, and whether predicted capacity changes can be used to decide when to run all-reduce.

\subsection{Main Contributions}

This paper presents \emph{Predictive Collective-Aware Orbital Routing} (PCOR), a routing architecture for AI compute clusters in LEO, and uses it to study which design choices matter for such clusters. PCOR is designed for deterministic orbital motion, distance-dependent optical links, synchronous collective communication, and radiation-induced satellite failures. The main contributions are as follows.

\begin{itemize}

\item \textbf{System model:}
We build a model that links orbital dynamics, optical links, training traffic, and radiation-induced failures for an 81-satellite cluster. We show that, for the cluster design of~\cite{spacebased2025}, the cluster rotates as a rigid body in a scaled frame. As a result, link lengths change by a factor of two twice per orbit, and the whole configuration repeats every quarter orbit. Each link is modeled as a Gaussian beam with a photon-limited, rate-capped receiver.

\item \textbf{Collective routing with proven properties:}
We prove that the ring built from a maximum spanning tree has the largest bottleneck bandwidth of any ring and uses every directed link at most once (Proposition~\ref{prop:ring_opt}). We extend this to several edge-disjoint trees that run in parallel, following~\cite{blink2020,forestcoll2026}. We also show that, under four stated constraints, a routing architecture needs time-indexed tables, a ring chosen for the largest bottleneck, precomputed backup routes, and constant-time lookup (Theorem~\ref{thm:irredundancy}).

\item \textbf{The PCOR architecture:}
PCOR precomputes three node-disjoint paths for every satellite pair, a ring for every snapshot, and backup rings for every set of up to two failed satellites. A timestamp rule keeps all satellites in agreement after a failure, and a scheduler uses the predictable changes in link capacity. All graph computations are done on the ground, so every on-board routing decision is a table lookup.

\item \textbf{Design findings:}
For a model with 70 billion parameters, two or three edge-disjoint trees make the all-reduce 1.95 times faster than a single ring recomputed at every snapshot. Orbit awareness gives smaller gains: recomputing the ring at every snapshot shortens the mean all-reduce time by 7.1\% relative to the best fixed ring, and the scheduler by a further 9.9\%, excluding waiting time. These gains hold for 25 to 169 satellites but disappear when the links reach the transceiver rate limit. Unicast delivery stays at 100\% for up to two failures and at 99.93\% when failures are 35 times more frequent than expected. Backup rings increase 7-day training throughput by 5.2\% compared with per-snapshot rings that wait for failed satellites to reboot. A fast on-board ring rebuild performs almost as well, so the main value of precomputation is that every route can be checked on the ground before use.

\end{itemize}

\section{Related Work}
\label{sec:related_work}

PCOR draws on three research areas: routing in satellite networks, collective communication for distributed AI training, and orbital computing infrastructure.

\subsection{Routing in Satellite Networks}

Early satellite routing protocols borrowed ideas from terrestrial networking. Reactive protocols such as Open Shortest Path First (OSPF) and Intermediate System to Intermediate System (IS-IS) recompute routes after they detect a topology change \cite{francois2007}. This works well on the ground, but it is a poor fit for orbital AI clusters, where the topology changes are predictable. Recomputing routes for predictable changes adds delay and on-board work that synchronous training cannot afford.

To exploit orbital predictability, \cite{werner1997} introduced virtual-topology routing, which divides the orbit into a sequence of static snapshots, each with a precomputed routing table. This reduces online routing overhead and remains one of the most influential ideas in LEO networking. Later studies added load balancing and multipath forwarding \cite{ekici2001,mauger1997}. These approaches, however, are designed for shortest-path unicast traffic rather than collective AI traffic. PCOR instead builds communication rings that maximize the bottleneck bandwidth of synchronous all-reduce.

Multipath routing methods such as Equal-Cost Multi-Path (ECMP) \cite{hopps2000} and $k$-shortest-path routing \cite{yen1971} improve resilience by providing several paths between node pairs. They are not designed for time-varying orbital topologies, and they do not handle participant failure in a synchronous ring. PCOR extends time-indexed routing to collective traffic, with node-disjoint paths and failure-aware ring families computed for every snapshot.

Contact Graph Routing (CGR) \cite{cgr_overview,alhajj2024,madoery2023} is widely used in delay-tolerant satellite networking. CGR represents the network as a schedule of future contacts and computes routes over it. CGR exploits orbital predictability, but it is designed for intermittent store-carry-forward communication rather than continuously connected clusters, and it targets unicast delivery rather than synchronous collective communication.

Learning-based routing methods that use reinforcement learning and graph neural networks have also been proposed for LEO constellations \cite{soret2023qlearning,chou2025spatial,skylink2025}. They adapt routing decisions to traffic and topology changes, but they optimize unicast metrics such as delay or throughput and require online policy evaluation. This makes them hard to use in synchronous orbital AI clusters, where predictable, low-latency operation is essential. PCOR uses fully precomputed, deterministic routing with constant-time forwarding.

\subsection{Collective Communication for Distributed AI Training}

Collective communication is a key part of distributed AI training. Ring all-reduce \cite{patarasuk2009} is one of the most widely used algorithms because it is bandwidth-optimal. Frameworks such as the NVIDIA Collective Communications Library (NCCL) \cite{nccl2024} rely heavily on ring-based collectives across GPU clusters. These systems assume a static network in which the rings are built once and reused throughout training.

Several works synthesize collective algorithms for a given topology. For example, the Topology-Aware Collective Communication Library (TACCL) \cite{taccl2023} generates communication schedules for specific network topologies. Such methods work well for static interconnects, but they do not consider link capacities that change with orbital motion. Recent work \cite{hammer2025short} revisited ring all-reduce under realistic propagation delays, again for fixed network graphs.

Splitting a collective over several spanning trees is also an established idea. Blink~\cite{blink2020} packs spanning trees to use all links of heterogeneous GPU interconnects, and ForestColl~\cite{forestcoll2026} constructs broadcast and aggregation spanning trees that reach the largest throughput a given topology allows, in polynomial time. These systems target fixed topologies inside a data center. Our multi-tree variant uses the same principle, but the trees must be recomputed as link lengths change with the orbit, and fallback tree sets must be prepared for failed satellites. We use a simple packing that maximizes the common bottleneck of the trees; a throughput-optimal construction such as ForestColl could replace it within the same per-snapshot framework.

Communication-efficient training methods such as Distributed Low-Communication training (DiLoCo) \cite{douillard2023} reduce synchronization frequency by running several local optimization steps between global synchronizations. These methods complement PCOR. In our framework, local steps can be run while the scheduler waits for a period of higher link capacity.

Fault-tolerant collective communication has been studied widely in high-performance computing. Existing approaches rely on checkpointing, elastic recovery, or online reconfiguration after a failure, as supported by the user-level failure mitigation (ULFM) interface of the Message Passing Interface (MPI)~\cite{bland2013ulfm}. These mechanisms need on-board computation and coordination at the time of the failure. PCOR instead precomputes failure-aware ring families that can be activated with a table lookup.

\subsection{Orbital AI Infrastructure and Edge Computing}

Orbital AI infrastructure has recently attracted industrial and academic interest. Google's Project Suncatcher \cite{spacebased2025} gave one of the first system-level studies of space-based TPU clusters, covering orbital design, radiation effects, and FSO links. Starcloud \cite{starcloud2025}, Kepler Communications \cite{kepler2026}, and the European ASCEND initiative \cite{ascend2024} are also studying orbital data centers. These efforts show the practical relevance of space-based AI computing, but they do not address the routing and collective communication questions studied here. P\'enot and Balakrishnan~\cite{penot2026} design dense planar and three-dimensional cluster formations whose inter-satellite links remain unobstructed over the whole orbit, and show that a VL2-like Clos datacenter network can be mapped onto these links. Their network is fixed over the orbit, and they do not model link capacities, collective traffic, or satellite failures, which are the focus of PCOR.

Orbital edge computing (OEC) is another active field \cite{yin2025survey}. Most OEC architectures distribute computation across widely separated satellites with intermittent connectivity and task offloading. PCOR instead targets tightly coordinated co-orbital clusters for synchronous distributed training, in which all satellites take part in every collective operation.

Federated learning over satellite constellations has also received attention \cite{matthiesen2024federated,razmi2022ondemand}. These approaches avoid strict synchronization by letting satellites train independently and exchange model updates periodically. This suits intermittent links, but it differs from the synchronous, all-reduce-based training used for large-scale model pretraining, which is the setting of PCOR.

\subsection{Positioning of PCOR}

Existing routing approaches address only some of the requirements of orbital AI clusters. Reactive terrestrial protocols recover from faults but do not exploit orbital predictability. Virtual-topology routing exploits deterministic motion but remains unicast-oriented. Multipath routing improves resilience but does not recover collective operations. Contact-graph routing exploits temporal connectivity but targets intermittent delay-tolerant links. Learning-based routing adapts to change but sacrifices deterministic, low-latency operation. 

To the best of our knowledge, PCOR is the first routing architecture designed for synchronous all-reduce over tightly coordinated orbital AI clusters. It targets the bottleneck bandwidth of the all-reduce ring, rather than individual unicast paths, as the main routing objective, and computes the rings and their recovery routes on the ground from the predicted orbit, so every on-board routing decision is a table lookup.

\section{System Model}
\label{sec:system_model}

\subsection{Orbital Constellation Model}
\label{sec:orbital_model}

\begin{figure*}[t]
    \centering
    \includegraphics[width=0.95\textwidth]{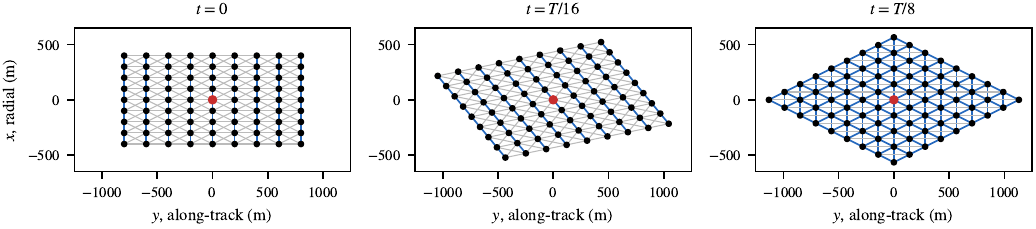}
    \caption{The $N = 81$ satellite cluster in the orbital plane of the LVLH frame at three times, with $x$ radial and $y$ along-track. The reference satellite $S_0$ is shown in red. Lines show the 272 ISLs (lattice neighbours); links shorter than 160~m are drawn in blue. The configuration at $t = T/4$ is the configuration at $t = 0$ with the satellites relabelled.}
    \label{fig:cluster}
\end{figure*}

We consider a cluster of $N = N_s^2$ satellites with $N_s = 9$, so $N = 81$, as shown in Fig.~\ref{fig:cluster}. The satellites are in a sun-synchronous LEO at an altitude of $h = 650$~km with inclination $i \approx 97.96^\circ$. The mean motion is
\begin{equation}
    n = \sqrt{\mu/a^3},
    \label{eq:mean_motion}
\end{equation}
where $\mu = 3.986\times 10^{14}\,\mathrm{m^3/s^2}$ is Earth's gravitational parameter, $a = R_E + h = 7.021\times 10^6$~m is the semi-major axis, and $R_E = 6371$~km is Earth's radius. The orbital period is $T = 2\pi/n \approx 5855$~s.

We take a reference satellite $S_0$ on a circular orbit of radius $a$ and place the origin of a local-vertical/local-horizontal (LVLH) frame at its center of mass. In this frame, $x$ is the radial displacement (away from Earth), $y$ is the along-track displacement, and $z$ is the cross-track displacement, as in the standard Hill--Clohessy--Wiltshire (HCW) model~\cite{clohessy1960}. The motion of any other satellite $\ell$ relative to $S_0$, linearized about the reference orbit, follows the HCW equations
\begin{align}
    \ddot{x} - 2n\dot{y} - 3n^2 x &= u_x, \label{eq:hcw_x}\\
    \ddot{y} + 2n\dot{x} &= u_y, \label{eq:hcw_y}\\
    \ddot{z} + n^2 z &= u_z, \label{eq:hcw_z}
\end{align}
where $u_x, u_y, u_z$ are control (thrust) accelerations.

For free fall ($u_x = u_y = u_z = 0$), the HCW equations have the closed-form solution~\cite{alfriend2010}
\begin{align}
    x(t) &= \left(4 x_0 + \tfrac{2\dot{y}_0}{n}\right) + \tfrac{\dot{x}_0}{n}\sin(nt) \nonumber\\
         &\quad - \left(3 x_0 + \tfrac{2\dot{y}_0}{n}\right)\cos(nt), \label{eq:hcw_x_sol}\\
    y(t) &= y_0 - \tfrac{2\dot{x}_0}{n}\left(1 - \cos(nt)\right) \nonumber\\
         &\quad + \left(6 x_0 + \tfrac{4\dot{y}_0}{n}\right)\sin(nt) - \left(6n x_0 + 3\dot{y}_0\right)t, \label{eq:hcw_y_sol}\\
    z(t) &= z_0\cos(nt) + \tfrac{\dot{z}_0}{n}\sin(nt), \label{eq:hcw_z_sol}
\end{align}
where $(x_0, y_0, z_0, \dot{x}_0, \dot{y}_0, \dot{z}_0)$ are the initial relative position and velocity of satellite $\ell$ (the subscript $\ell$ is omitted).

The last term of \eqref{eq:hcw_y_sol}, $-(6n x_0 + 3\dot{y}_0)t$, is a secular along-track drift. To obtain a bounded relative orbit, we impose the drift-free condition
\begin{equation}
    \dot{y}_0 = -2 n\, x_0, \label{eq:drift_free}
\end{equation}
which makes the semi-major axes of $S_0$ and $S_\ell$ equal. The in-plane motion then becomes
\begin{align}
    x(t) &= A\cos(nt + \phi),\\
    y(t) &= y_c - 2 A\sin(nt + \phi),
\end{align}
with $A = \sqrt{x_0^2 + (\dot{x}_0/n)^2}$ and $\tan\phi = -\dot{x}_0/(n x_0)$. Here, $y_c = y_0 - 2\dot{x}_0/n$ denotes the along-track centre of the relative ellipse, i.e., the mean along-track offset of satellite $\ell$ from $S_0$ over one orbital period. Every drift-free relative orbit is a $2{:}1$ ellipse: the along-track amplitude is twice the radial amplitude, and the satellite completes one orbit per orbital period.

We use the planar cluster design of~\cite{spacebased2025}, in which all satellites lie in the orbital plane ($z_0 = \dot{z}_0 = 0$) and all relative ellipses share the centre $y_c = 0$. Satellite $\ell$ has lattice indices $(i_\ell, j_\ell) \in \{0, \ldots, 8\}^2$, and its initial state is
\begin{equation}
\begin{aligned}
    x_0 &= s\,(i_\ell - 4), & y_0 &= 2s\,(j_\ell - 4),\\
    \dot{x}_0 &= n\,y_0/2, & \dot{y}_0 &= -2n\,x_0,
\end{aligned}
    \label{eq:initial_conditions}
\end{equation}
with lattice spacing $s = 100$~m. The reference satellite $S_0$ has indices $(4,4)$. Substituting \eqref{eq:initial_conditions} into \eqref{eq:hcw_x_sol}--\eqref{eq:hcw_y_sol} gives
\begin{equation}
\begin{aligned}
    x(t) &= x_0\cos(nt) + \tfrac{y_0}{2}\sin(nt),\\
    y(t) &= y_0\cos(nt) - 2x_0\sin(nt).
\end{aligned}
    \label{eq:cluster_motion}
\end{equation}
In the scaled coordinates $\mathbf{u} = (x, y/2)$, \eqref{eq:cluster_motion} is a rotation, $\mathbf{u}(t) = \mathbf{Q}(-nt)\,\mathbf{u}(0)$, where $\mathbf{Q}(\cdot)$ is the $2\times 2$ rotation matrix. The cluster is therefore a square grid of spacing $s$ that rotates rigidly in the $\mathbf{u}$ frame. This has three consequences that matter for routing.

First, consider two satellites whose separation in the $\mathbf{u}$ frame has length $\varrho$ and angle $\psi$ at $t = 0$. Their physical distance is
\begin{equation}
    d(t) = \varrho\sqrt{\cos^2(\psi - nt) + 4\sin^2(\psi - nt)},
    \label{eq:pair_distance}
\end{equation}
which oscillates between $\varrho$ and $2\varrho$ twice per orbit. Lattice neighbours along a grid axis ($\varrho = s$) are therefore between 100~m and 200~m apart, and diagonal neighbours ($\varrho = \sqrt{2}s$) between 141~m and 283~m apart, in agreement with~\cite{spacebased2025}.

Second, links in different directions do not change together. When the links along one grid axis are shortest, the links along the other axis are longest. Because \eqref{eq:cluster_motion} preserves area in the orbital plane, every grid cell keeps the area $2s^2$, so the product of the lengths of its two grid-axis links is always at least $2s^2$. The two links can therefore never be at their minimum length of $s$ at the same time, and the cluster never contracts as a whole.

Third, the square grid is unchanged by a $90^\circ$ rotation. The configuration at time $t + T/4$ is the configuration at time $t$ with the satellites relabeled:
\begin{equation}
    d_{\ell m}(t + T/4) = d_{\varphi(\ell)\varphi(m)}(t),
    \label{eq:symmetry}
\end{equation}
where $\varphi$ maps the centered lattice index $(i-4, j-4) = (p, q)$ to $(q, -p)$. All link capacities and all routing quantities are therefore periodic with period $T/4 \approx 1464$~s, up to relabeling.

The model above assumes a spherical Earth. The $J_2$ term of Earth's gravity field slowly distorts the cluster; \cite{spacebased2025} reports that adjusting the ellipse axis ratio to $2{:}1.0037$ keeps the residual drift below 3~m/s per year per kilometer of cluster radius. We compute the routing tables from \eqref{eq:cluster_motion} and assume that the formation is held in place by station-keeping, so that the slow residual drift remains small.

\subsection{Network Model}
\label{sec:network_model}

Each satellite carries one FSO terminal for each of its lattice neighbours (up to eight: two along each grid axis and four diagonal). Let $E_{\mathrm{L}}$ be the set of lattice-neighbour pairs, $d_{ij}(t_\kappa)$ the distance between $S_i$ and $S_j$ at snapshot $t_\kappa$, and $d_{\max} = 300$~m the maximum ISL range.

\begin{definition}[Time-Varying Cluster Graph]
The cluster is modeled by the time-varying graph $G(t_\kappa) = (V, E(t_\kappa), w(t_\kappa))$, where $V = \{S_i : 0 \le i \le N-1\}$ and
$E(t_\kappa) = \{(S_i, S_j) \in E_{\mathrm{L}} : d_{ij}(t_\kappa) \le d_{\max}\}.$
The edge weight $w_{ij}(t_\kappa) = B_{ij}(t_\kappa) = B\big(d_{ij}(t_\kappa)\big)$ is the link capacity given by \eqref{eq:link_capacity} below.
\end{definition}

By \eqref{eq:pair_distance}, every lattice-neighbour pair stays within 282.8~m, so $E(t_\kappa) = E_{\mathrm{L}}$ for all $\kappa$: the edge set is fixed, with $|E| = 272$ links, and only the link capacities change. Pairs that are two grid steps apart, such as $(i,j)$ and $(i+2,j)$, are within 300~m for part of each orbit (for this pair, between 200 and 400~m, and within 300~m about 45\% of the time). We do not use them as links: each satellite carries eight terminals, one per lattice neighbour, and a link that is available only part of the time would have to be acquired and released twice per orbit. Keeping the link set fixed means that only the link capacities change over time. Each link is full duplex, and each direction has capacity $B_{ij}$.

\subsubsection*{Link capacity model}
Following the link analysis of~\cite[Sec.~4.2]{spacebased2025}, we treat each link as photon-limited: the achievable rate is proportional to the received optical power for a fixed number of photons per bit. We compute the received power using a Gaussian-beam model valid in both the near field and the far field. The transmitted beam has waist radius $w_0$ at the transmitter and Rayleigh range $z_R = \pi w_0^2/\lambda$, so its radius at distance $d$ is
\begin{equation}
    w(d) = w_0\sqrt{1 + (d/z_R)^2}.
    \label{eq:beam_radius}
\end{equation}
A circular receive aperture of radius $a_r$ collects the fraction
\begin{equation}
    \eta(d) = 1 - \exp\!\left[-\frac{2a_r^2}{w(d)^2}\right]
    \label{eq:eta}
\end{equation}
of the beam power. The received power per wavelength is
\begin{equation}
    P_r(d) = P_t\,10^{-L_{\mathrm{sys}}/10}\,\eta(d),
    \label{eq:pr}
\end{equation}
where $P_t$ is the transmit power per wavelength and $L_{\mathrm{sys}}$ (in dB) lumps the remaining coupling, optical, and pointing losses. With $\rho$ photons needed per useful bit, photon energy $hc/\lambda$, and a transceiver line rate $R_{\max}$, the rate per wavelength and the capacity of a link that carries $N_\lambda$ wavelengths are
\begin{align}
    R(d) &= \min\!\left\{R_{\max},\; \frac{P_r(d)}{\rho\,hc/\lambda}\right\}, \label{eq:rate}\\
    B(d) &= N_\lambda\, R(d). \label{eq:link_capacity}
\end{align}
For $d \gg z_R$, $\eta(d) \approx 2a_r^2 z_R^2/(w_0^2 d^2)$ and \eqref{eq:link_capacity} reduces to the inverse-square law of~\cite{spacebased2025}; for $d \ll z_R$, $\eta(d)$ is almost constant and so is $B(d)$.

\begin{table}[t]
\centering
\caption{FSO link parameters.}
\label{tab:link}
\begin{tabular}{lll}
\toprule
Parameter & Symbol & Value \\
\midrule
Wavelength & $\lambda$ & 1550~nm \\
Beam waist radius & $w_0$ & 6~mm \\
Rayleigh range & $z_R$ & 72.97~m \\
Receive aperture radius & $a_r$ & 10~mm \\
Transmit power per wavelength & $P_t$ & $-10$~dBm \\
System loss & $L_{\mathrm{sys}}$ & 8.3~dB \\
Photons per useful bit & $\rho$ & 250 \\
Line rate per wavelength & $R_{\max}$ & 400~Gb/s \\
DWDM wavelengths & $N_\lambda$ & 24 \\
\bottomrule
\end{tabular}
\end{table}

\begin{figure}[t]
    \centering
    \includegraphics[width=\columnwidth]{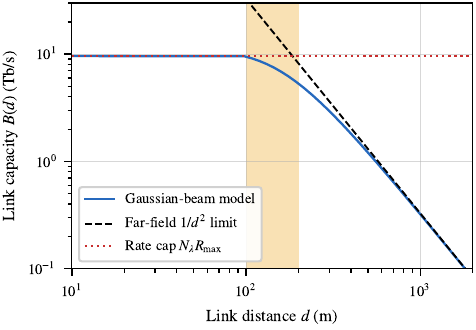}
    \caption{Link capacity $B(d)$ of \eqref{eq:link_capacity} for the parameters of Table~\ref{tab:link} (solid), its far-field $1/d^2$ limit (dashed), and the rate cap $N_\lambda R_{\max} = 9.6$~Tb/s (dotted). The shaded band is the 100--200~m range of the grid-axis links.}
    \label{fig:link_model}
\end{figure}

Table~\ref{tab:link} lists the parameters, and Fig.~\ref{fig:link_model} shows $B(d)$. The value $\rho = 250$ adds a margin of 1.1~dB to the 195 photons per bit implied by the $-20$~dBm sensitivity of 400~Gb/s coherent transceivers reported in~\cite{spacebased2025}, to account for coding and framing overhead. Over the link lengths in the cluster, $d/z_R$ lies between 1.37 and 3.88, so the links operate between the near field and the far field. The capacity is 9.47~Tb/s at 100~m, 5.31~Tb/s at 200~m, and 3.25~Tb/s at 283~m. The rate cap is not reached for $d \ge 100$~m.

The variation of $B$ with distance results from the chosen transmit power. Raising $P_t$ to $-7.4$~dBm per wavelength would bring every link of up to 200~m to the cap of 9.6~Tb/s. In that case, the grid-axis links would have constant capacity, and only the diagonal links would vary. The values of $P_t$ and $L_{\mathrm{sys}}$ in Table~\ref{tab:link} are assumptions, not measured values, and they decide whether the links are photon-limited or rate-capped. Section~\ref{sec:results_link_budget} therefore repeats the main comparisons for $P_t$ between $-16$ and $-4$~dBm.

\subsection{Traffic Model}
\label{sec:traffic_model}

Distributed training in a satellite cluster can use ring all-reduce, all-to-all, or pipeline-parallel communication, depending on the parallelism strategy. We focus on ring all-reduce.

In data-parallel training, each satellite $S_i$ processes its own mini-batch and computes a local gradient $g_i \in \mathbb{R}^d$. Before the model is updated, all satellites need the global gradient
\begin{equation}
    g^* = \sum_{i=0}^{N-1} g_i.
\end{equation}
Ring all-reduce computes $g^*$ without a central server. The satellites form a logical ring with ordering $\pi$, and the gradient of $M$ bits is split into $N$ shards of $M/N$ bits. The algorithm has two phases, reduce-scatter and all-gather, each with $N-1$ steps. In each step, every ring member sends one shard to its successor. Each satellite therefore sends $2(N-1)M/N$ bits in total. On a single ring of identical links, this makes ring all-reduce bandwidth-optimal~\cite{patarasuk2009}.

Consecutive ring members need not be physical neighbours. Ring step $i$, from $\pi_i$ to $\pi_{i+1}$, is carried over a path $\mathcal{P}_i$ in $G(t_\kappa)$. Its effective bandwidth $\tilde{B}_i$ is the smallest link capacity on $\mathcal{P}_i$, and its latency $\tau_i$ is the propagation delay along $\mathcal{P}_i$ (we assume cut-through forwarding). All steps run in parallel, and a step of the algorithm ends when the slowest ring step has delivered its shard. The all-reduce completion time is therefore
\begin{equation}
    T_{\mathrm{AR}}(\pi, t_\kappa) = 2(N-1)\,\max_{i}\left(\frac{M}{N\,\tilde{B}_i(t_\kappa)} + \tau_i\right),
    \label{eq:t_ar}
\end{equation}
provided that no directed link is shared by two ring steps (Proposition~\ref{prop:ring_opt}(c) shows that PCOR's rings satisfy this). When the latency terms are small, \eqref{eq:t_ar} is close to
\begin{equation}
    T_{\mathrm{AR}} \approx \frac{2(N-1)}{N}\cdot\frac{M}{B_{\min}(\pi, t_\kappa)},
    \label{eq:t_ar_approx}
\end{equation}
where
\begin{equation}
    B_{\min}(\pi, t_\kappa) = \min_{i} \tilde{B}_i(t_\kappa)
    \label{eq:b_min}
\end{equation}
is the bottleneck bandwidth of the ring. Thus $B_{\min}$ sets the completion time.

\subsection{Fault Model}
\label{sec:fault_model}

An SEFI occurs when an ionizing particle disturbs a control circuit rather than a memory cell, for example, a power-management state machine, a clock-distribution phase-locked loop (PLL), or a configuration register. The affected system can hang or enter a safe mode and must be rebooted. Radiation tests in~\cite{spacebased2025} found host-system SEFIs at about one event per 450~rad(Si) for the CPU and one per 400~rad(Si) for memory, with an expected dose of about 150~rad(Si) per year at the target orbit. A satellite with many host systems therefore experiences SEFIs much more often than a single host. We assume a rate of $r = 1/3.5$ events per day per satellite, which corresponds to roughly 150 host systems per satellite, and a recovery time of $T_{\mathrm{reboot}} = 3$~min. Because the true values depend on the satellite design, we also study $r$ over two orders of magnitude in Section~\ref{sec:results_fault_rate}.

During a reboot, the satellite is absent from the network. Its ISLs are dark, it cannot take part in any all-reduce, and its vertex and all incident edges are removed from $G(t_\kappa)$. SEFIs are the failures that PCOR is designed to absorb.

Particle hits are statistically independent across satellites, so the fleet-wide SEFI arrivals form, to a very good approximation, the superposition of $N = 81$ independent Poisson processes with rate $r$ each.\footnote{Strictly, a satellite cannot fail again while it reboots; since $r T_{\mathrm{reboot}} \approx 6 \times 10^{-4}$, the difference is negligible. The simulations of Section~\ref{sec:results} model it exactly.} The aggregate arrival rate is
\begin{equation}
    \lambda = N r = 81 \times \frac{1}{3.5} \approx 23.1~\text{events/day}.
    \label{eq:lambda_fleet}
\end{equation}
That is, about one SEFI somewhere in the cluster every 62 minutes.

Because the Poisson process is memoryless, a satellite's recent history does not change its failure probability. Precomputed routing tables are therefore valid regardless of individual fault history.

The number of satellites in reboot at a given time is the number of busy servers in an $M/G/\infty$ queue with arrival rate $\lambda$ and fixed service time $T_{\mathrm{reboot}}$. In steady state, this number is Poisson-distributed with mean
\begin{equation}
    \mathbb{E}[\mathrm{down}] = \lambda T_{\mathrm{reboot}} = 23.1 \times \frac{3}{1440} \approx 4.8 \times 10^{-2}.
    \label{eq:e_down}
\end{equation}
The probability that at least one satellite is in reboot is $1 - e^{-\mathbb{E}[\mathrm{down}]} \approx 4.7\%$. The probability that two or more satellites are offline at the same time is
\begin{equation}
    \Pr(\mathrm{down} \ge 2) = 1 - e^{-\mathbb{E}[\mathrm{down}]}(1 + \mathbb{E}[\mathrm{down}]) \approx 1.1 \times 10^{-3},
    \label{eq:pr_down2}
\end{equation}
and $\Pr(\mathrm{down} \ge 3) \approx 1.8 \times 10^{-5}$. Over a training run of $D$ days, the cluster sees about $23D$ SEFIs on average, so SEFIs are certain to occur and must be handled without long stalls.

\subsection{The Four Routing Constraints}
\label{sec:constraints}

The satellite cluster differs from both terrestrial data centers and conventional satellite networks. Four constraints follow from its physical and operational properties. Together they limit the design space of routing algorithms, and no existing class of algorithms meets all four, which motivates PCOR.

\subsubsection*{Deterministic topology (C1)}
In most networks, topology changes are unpredictable, so protocols such as Open Shortest Path First (OSPF) and the Border Gateway Protocol (BGP) react to changes. They detect them, flood updates, and recompute paths online. In the satellite cluster, the motion of every satellite relative to $S_0$ follows \eqref{eq:cluster_motion}, apart from slow perturbations such as $J_2$ \cite{clohessy1960,schweighart2002}. The link lengths and capacities at any future time can therefore be computed in advance. C1 calls for a precomputed, time-indexed routing architecture.

\subsubsection*{Collective-first traffic (C2)}
In a conventional network, routing aims to minimize latency or maximize throughput for unicast flows, and shortest-path algorithms such as Dijkstra and Bellman--Ford are built around this objective. In the satellite cluster, the main traffic is ring all-reduce, whose completion time is set by the ring's bottleneck bandwidth \eqref{eq:b_min}. The routing objective is therefore to find the ring
\begin{equation}
    \pi^* = \arg\max_\pi \min_{i} \tilde{B}_i(t_\kappa).
    \label{eq:max_bottleneck}
\end{equation}
This objective differs from shortest-path routing in three ways. It maximizes a minimum rather than minimizing a sum, it must visit every vertex exactly once, and it targets the worst link rather than the average.

\subsubsection*{Probabilistic node failures (C3)}
As discussed in Section~\ref{sec:fault_model}, SEFIs take satellites offline for $T_{\mathrm{reboot}} \approx 3$~min at an aggregate rate of $\lambda \approx 23$ events per day, so failures are unavoidable over days of training.

Conventional networks handle failures by re-convergence. The failure is detected, updates are flooded, and routing tables are recomputed, which takes milliseconds to seconds~\cite{francois2007}. This is a poor fit for the satellite cluster for two reasons. First, all-reduce is synchronous: if one ring member fails during the operation, the whole ring stops and the operation must be restarted. Second, re-convergence needs on-board computation and message exchange at the time of the failure.

C3 therefore requires that, when an SEFI is detected, the system switches to a precomputed plan that excludes the failed satellite at both the unicast layer and the collective layer (the ring itself). Both plans must be selectable with an $O(1)$ table lookup.

\subsubsection*{Zero routing overhead (C4)}
In a terrestrial network with millisecond round-trip times, a routing computation of a few microseconds is negligible. In the satellite cluster, the propagation delay of one hop is bounded by the maximum ISL range,
\begin{equation}
    \tau_{\mathrm{prop}}^{\mathrm{hop}} \le \frac{d_{\max}}{c} = \frac{300~\mathrm{m}}{3\times 10^8~\mathrm{m/s}} = 1.0\,\mu\mathrm{s}.
    \label{eq:prop_hop}
\end{equation}
The hop diameter of the cluster graph is eight hops, and it stays at most nine hops with up to two failed satellites. The ring steps of PCOR follow tree paths that can be longer; in our cluster the longest ring step has 31 hops and a propagation delay of 13.3~$\mu$s. Any protocol that needs link-state flooding or distance-vector exchange would span many such hop delays, and even fast re-route schemes need tens of milliseconds~\cite{francois2007}. The per-packet routing decision must therefore take $O(1)$ operations, independent of $N$, $|E|$, and $K$: a clock read, an integer division, and a small number of table accesses.

\begin{table}[t]
\centering
\caption{Constraint satisfaction by routing algorithm class.}
\label{tab:constraints}
\begin{tabular}{lcccc}
\toprule
Algorithm & C1 & C2 & C3 & C4 \\
\midrule
OSPF / IS-IS & $\times$ & $\times$ & $\times$ & $\times$ \\
Virtual topology~\cite{werner1997} & \checkmark & $\times$ & $\times$ & \checkmark \\
ECMP~\cite{hopps2000} & $\times$ & $\times$ & $\sim$ & \checkmark \\
$k$-shortest paths~\cite{yen1971} & $\times$ & $\times$ & $\sim$ & \checkmark \\
Jupiter / Clos~\cite{singh2015} & $\times$ & $\sim$ & $\sim$ & \checkmark \\
PCOR (proposed) & \checkmark & \checkmark & \checkmark & \checkmark \\
\bottomrule
\end{tabular}
\\[2pt]
\footnotesize \checkmark: fully satisfies; $\sim$: partially satisfies (for C3: unicast fallback only); $\times$: does not satisfy.
\end{table}

Table~\ref{tab:constraints} shows that each existing algorithm class violates at least one constraint. Taken together, the four constraints point to a precomputed, bottleneck-aware, fault-resilient routing-table architecture.

\section{The PCOR Algorithm}
\label{sec:algorithm}

\subsection{Two Layers of Routing State}
\label{sec:two_layers}

PCOR keeps routing state at two layers.
\begin{itemize}
    \item The \emph{collective layer} carries the all-reduce traffic. It consists of the ring ordering $\pi$ together with the spanning tree from which the ring is built. Each ring step is routed along the tree path between consecutive ring members. Every satellite is a ring member, so an SEFI on any satellite breaks the current ring, both as a participant and as a relay. PCOR therefore precomputes a ring family $\{\pi^{(F)}(t_\kappa)\}$ indexed by the set $F$ of failed satellites.
    \item The \emph{unicast layer} carries all other traffic between pairs of satellites, such as control messages, checkpoint transfers, data loading, and traffic to and from the ground-link satellites. It uses the temporal routing table $\mathcal{R}$, which stores $k$ node-disjoint paths for each source--destination pair, so a relay failure does not interrupt delivery between two working satellites.
\end{itemize}
Together, the two layers tolerate any failure set $F$ with $|F| \le \min(k-1, f_{\max})$ through table lookups, where $f_{\max}$ is the largest failure-set size covered by the ring family.

\subsection{Necessity Argument}
\label{sec:necessity}

We first show that each component of PCOR is needed by any algorithm that satisfies C1--C4. Removing any one component violates at least one constraint.

\begin{theorem}
\label{thm:irredundancy}
Let $\mathcal{A}$ be a routing algorithm that satisfies constraints C1--C4 for the satellite cluster of Section~\ref{sec:system_model}. Then $\mathcal{A}$ must include
\begin{enumerate}
    \item[(i)] a time-indexed routing table $\mathcal{R}$ precomputed from the orbital dynamics (needed for C1 and C4),
    \item[(ii)] a ring ordering $\pi$ that targets the maximum-bottleneck objective \eqref{eq:max_bottleneck} (needed for C2),
    \item[(iii)] at least two node-disjoint unicast paths per source--destination pair and at least one precomputed alternative ring per single-satellite failure (needed for C3),
    \item[(iv)] an $O(1)$ online lookup mechanism (needed for C4).
\end{enumerate}
\end{theorem}

\begin{proof}
See Appendix~\ref{app:proof}.
\end{proof}

Theorem~\ref{thm:irredundancy} holds only under the constraints C1--C4, which are design requirements rather than physical laws. In particular, C4 excludes on-board graph computation. A designer who accepts on-board computation could instead rebuild the ring after each failure; Section~\ref{sec:results_throughput} shows the costs and gains of this alternative.

Theorem~\ref{thm:irredundancy} requires \emph{at least} $k=2$ disjoint paths per pair and \emph{at least} one alternative ring per single failure. PCOR uses $k = 3$ and $f_{\max} = 2$, so that it also absorbs two concurrent failures. Section~\ref{sec:results_packet_delivery} gives the empirical support for $k = 3$. Note that $k = 3$ is also the largest value that every pair admits in our cluster, because the corner satellites have only three neighbours.

\subsection{Architecture: Offline and Online Phases}
\label{sec:architecture}

PCOR moves all expensive work to the ground. It has two phases.
\begin{itemize}
    \item \emph{Offline phase} (on the ground, before upload): From the known orbital parameters, compute the complete routing state for one orbit: the unicast table $\mathcal{R}$ with its node-membership table $\mathcal{M}$, the ring family $\Pi = \{\pi^{(F)}(t_\kappa)\}$, and the high-bandwidth window set $\mathcal{W}$. Upload them to every satellite.
    \item \emph{Online phase} (in orbit): Each satellite reads the current time, computes a snapshot index, and looks up the next hop, the ring forwarding entry, or the dispatch decision. No graph algorithm and no routing message exchange is run on board for forwarding.
\end{itemize}
The four components are described below. Algorithms~\ref{alg:offline} and~\ref{alg:online} give the complete offline and online procedures, and Fig.~\ref{fig:arc} summarizes the architecture.

\subsubsection{Component 1 -- Temporal routing table (addresses C1 and C4)}
\label{sec:component1}

By \eqref{eq:pair_distance}, the length of every ISL changes by a factor of two over half an orbit. Over the operating range, the capacity of a grid-axis link changes between 9.47 and 5.31~Tb/s, and that of a diagonal link between 7.63 and 3.25~Tb/s. A routing table computed for one orbital phase is therefore not the best choice at other phases. At the same time, C4 rules out online recomputation.

PCOR therefore divides the orbit into $K$ snapshots, precomputes a table for each snapshot, and selects the table at run time from the current time alone. We use $K = 200$ snapshots, each with duration $\Delta t = T/K \approx 29.3$~s. For each snapshot $t_\kappa = \kappa \Delta t$, the satellite positions are computed from \eqref{eq:cluster_motion} and the graph $G(t_\kappa)$ is built.

\begin{definition}[Temporal routing table]
\label{def:routing_table}
The temporal unicast routing table is a four-dimensional array
\begin{equation*}
\mathcal{R}: \{0, \ldots, K-1\} \times V \times V \times \{1, \ldots, k\} \to V,
\end{equation*}
where $\mathcal{R}[\kappa][\mathit{src}][\mathit{dst}][p]$ is the first hop of the $p$-th precomputed node-disjoint path from $\mathit{src}$ to $\mathit{dst}$ at snapshot $t_\kappa$. An auxiliary node-membership table $\mathcal{M}[\kappa][\mathit{src}][\mathit{dst}][p] \subseteq V$ stores the intermediate vertices of path $p$. The snapshot index $\kappa$ and the number of paths $k = 3$ are distinct symbols.
\end{definition}

Given the current time $t$, the snapshot index is
\begin{equation}
    \kappa(t) = \left\lfloor \frac{t \bmod T}{\Delta t} \right\rfloor,
    \label{eq:kappa}
\end{equation}
which takes one modular reduction and one integer division. The next hop is $\mathcal{R}[\kappa(t)][\mathit{src}][\mathit{dst}][p_{\mathrm{active}}]$, where $p_{\mathrm{active}}$ is the active path index maintained by the fault-handling mechanism of Component~3. Both operations are $O(1)$. Because of the symmetry \eqref{eq:symmetry}, the tables for $\kappa + K/4$ are relabeled copies of those for $\kappa$. Storage could be reduced fourfold by applying the relabeling map $\varphi$ of \eqref{eq:symmetry} at lookup time, but we do not use this here.

\subsubsection{Component 2 -- Max-bottleneck ring (addresses C2)}
\label{sec:component2}

By \eqref{eq:b_min}, the all-reduce completion time is set by the ring's bottleneck bandwidth, so the routing objective is \eqref{eq:max_bottleneck}. If consecutive ring members had to be physical neighbours, \eqref{eq:max_bottleneck} would be a bottleneck Hamiltonian-cycle problem, which is NP-hard in general. In PCOR, a ring step may use a multi-hop path, and in this setting the problem has a simple exact solution.

PCOR computes a maximum spanning tree (MaxST) $\mathcal{T}(t_\kappa)$ of $G(t_\kappa)$, with the link capacities $B_{ij}(t_\kappa)$ as weights, using Prim's algorithm. The ring $\pi(t_\kappa)$ is the depth-first-search (DFS) pre-order of $\mathcal{T}(t_\kappa)$. Each ring step, from $\pi_i$ to $\pi_{i+1}$ and from the last satellite back to the first, is routed along the unique path between the two satellites in $\mathcal{T}(t_\kappa)$.

\begin{proposition}
\label{prop:ring_opt}
Let $b^*$ be the smallest edge weight in a maximum spanning tree $\mathcal{T}$ of a connected graph $G$ with positive edge weights. Then:
\begin{enumerate}
    \item[(a)] every ring on the vertices of $G$, with any choice of paths for its steps, has bottleneck bandwidth at most $b^*$;
    \item[(b)] the DFS pre-order of $\mathcal{T}$, with each step routed along $\mathcal{T}$, has bottleneck bandwidth exactly $b^*$;
    \item[(c)] with this routing, each edge of $\mathcal{T}$ is used by exactly two ring steps, once in each direction, so no directed link carries more than one ring step.
\end{enumerate}
\end{proposition}

\begin{proof}
(a) Let $e^*$ be an edge of $\mathcal{T}$ with weight $b^*$. Removing $e^*$ splits the vertices into two non-empty sets $S$ and $V \setminus S$. By the cut property of maximum spanning trees, no edge of $G$ between $S$ and $V \setminus S$ has weight greater than $b^*$. Otherwise, replacing $e^*$ with that edge would yield a spanning tree with greater total weight. A ring visits both sets, so at least one ring step starts in $S$ and ends in $V \setminus S$. The path of that step contains an edge that crosses the cut, so its bottleneck is at most $b^*$. (b) Every step is routed inside $\mathcal{T}$, so every step bottleneck is at least $b^*$. Together with (a), the ring bottleneck equals $b^*$. (c) In DFS pre-order, the vertex $\pi_{i+1}$ is a child of $\pi_i$ or of one of its ancestors, so the tree path of step $i$ goes up from $\pi_i$ and then down one edge. Joining these paths, including the closing step to the root, gives the closed walk traced by depth-first search, which crosses every tree edge once downward and once upward.
\end{proof}

Proposition~\ref{prop:ring_opt} has two practical consequences. First, the MaxST-DFS ring is optimal for \eqref{eq:max_bottleneck}. Second, by part~(c), the all-reduce steps do not compete for link capacity when the ISLs are full duplex, so \eqref{eq:t_ar} applies without a sharing penalty. Since the link capacity decreases with distance, a maximum spanning tree for the weights $B_{ij}$ is also a minimum spanning tree for the distances $d_{ij}$.

Each ring step is forwarded in $O(1)$ time. For each ring, PCOR stores the tree parent, the pre-order index, and the index of the last descendant of every vertex. A satellite $w$ that receives a ring packet for destination $u$ forwards it to the child whose pre-order interval contains $u$ if $u$ lies in its subtree, and to its parent otherwise. This takes at most $\Delta_{\max} = 8$ comparisons.

\emph{Several edge-disjoint trees:} One ring uses only the $N-1 = 80$ tree links out of the 272 available. As NCCL does with multiple channels~\cite{nccl2024} and Blink does with packed spanning trees~\cite{blink2020}, the gradient can instead be split among several rings that run at the same time. If the rings are built on edge-disjoint spanning trees $\mathcal{T}_1, \ldots, \mathcal{T}_m$, they share no link, and by Proposition~\ref{prop:ring_opt}(c) no directed link carries more than one ring step. Ring $j$ carries a fraction $\alpha_j$ of the gradient, and the all-reduce ends when the slowest ring ends:
\begin{equation}
    T_{\mathrm{AR}} = \max_{j} T_{\mathrm{AR}}\big(\pi_j, t_\kappa; \alpha_j M\big), \qquad \alpha_j = \frac{b_j}{\sum_{l} b_l},
    \label{eq:t_ar_multi}
\end{equation}
where $T_{\mathrm{AR}}(\pi_j, t_\kappa; \alpha_j M)$ is \eqref{eq:t_ar} with $M$ replaced by $\alpha_j M$, and $b_j$ is the bottleneck of tree $\mathcal{T}_j$ at $t_\kappa$. Without the latency terms, this gives $T_{\mathrm{AR}} \approx 2(N-1)M / (N \sum_j b_j)$, so the trees should have large bottlenecks. In our cluster, at most three edge-disjoint spanning trees exist, because each corner satellite has only three links. PCOR finds them using a greedy algorithm on the union of $m$ graphic matroids: links are taken in decreasing order of capacity, and a link is kept if the kept links can still be partitioned into $m$ forests, which is tested with Edmonds' matroid partitioning algorithm~\cite{edmonds1965}. The result is $m$ edge-disjoint spanning trees whose smallest link capacity is as large as possible. If the graph does not contain $m$ such trees, for example, after a failure next to a corner, the largest number that exists is used. The fallback rings of Component~3 can be built in the same way. Each ring then stores up to three trees instead of one, so the ring storage of \eqref{eq:pi_storage} grows from 161~MB to at most 484~MB. The total upload becomes about 502~MB, which takes about 100~s at 40~Mb/s. We call this variant PCOR-$m$ and evaluate it in Section~\ref{sec:results_multitree}. Everywhere else, PCOR uses a single ring ($m = 1$), and by Proposition~\ref{prop:ring_opt} the MaxST-DFS ring is then optimal.

\subsubsection{Component 3 -- Two-layer fault resilience (addresses C3)}
\label{sec:component3}

With a single unicast path per pair and a single ring, any SEFI breaks some unicast paths and the ring. PCOR therefore precomputes fallbacks at both layers.

\paragraph{Unicast fallback paths}
Two paths are \emph{node-disjoint} if they share no intermediate vertices. This is the right notion of independence because an SEFI removes a satellite together with all its links. For each pair $(s, d)$ with $s \ne d$ and each snapshot $t_\kappa$, PCOR computes $k = 3$ node-disjoint paths from $s$ to $d$ with the smallest total length. We compute them as a minimum-cost flow of value $k$ on the graph in which every vertex is split into an input and an output copy joined by an arc of capacity one, using successive shortest paths; for $k=2$ this is the problem solved by the Suurballe--Tarjan algorithm~\cite{suurballe1984}. With Dijkstra's algorithm and node potentials, this takes $O(k(|E| + |V|\log |V|))$ time per pair and snapshot. The paths are sorted by length, their first hops are stored in $\mathcal{R}[\kappa][s][d][p]$ for $p \in \{1, 2, 3\}$, and their intermediate vertices are stored in $\mathcal{M}$.

\begin{theorem}
\label{thm:unicast_k}
Fix a source--destination pair $(s, d)$ with $s \ne d$ and a snapshot $t_\kappa$. If $k$ node-disjoint paths from $s$ to $d$ are precomputed at $t_\kappa$, then any set $F$ of failed satellites with $|F| \le k-1$ and $\{s, d\} \cap F = \emptyset$ disables at most $|F|$ of the paths, and an intact path is selected by an $O(1)$ array access.
\end{theorem}
\begin{IEEEproof}
The $k$ paths share no intermediate vertex, so each failed satellite in $V \setminus \{s, d\}$ lies on at most one of them. Hence $|F|$ failures disable at most $|F|$ paths, and at least $k - |F| \ge 1$ paths remain. The router selects the first intact path with one array access into $\mathcal{R}$.
\end{IEEEproof}

Theorem~\ref{thm:unicast_k} requires the endpoints $s$ and $d$ to be working. A failed endpoint is handled at the collective layer below.

\paragraph{Collective-layer ring family}
An SEFI on any satellite breaks the ring. To recover without re-convergence, PCOR precomputes rings for every set of failed satellites up to size $f_{\max}$.

\begin{definition}[Ring family]
\label{def:ring_family}
For each snapshot $t_\kappa$ and each set $F \subseteq V$ with $|F| \le f_{\max}$, the ring family $\Pi$ stores the ring $\pi^{(F)}(t_\kappa)$ and its spanning tree, obtained by the MaxST-DFS construction of Component~2 applied to the induced subgraph $G(t_\kappa)[V \setminus F]$.
\end{definition}

The cluster graph minus any two satellites remains connected, so every ring in $\Pi$ exists, and by Proposition~\ref{prop:ring_opt} each one is optimal for its set of working satellites. Removing satellites can lower the bottleneck bandwidth. Over all snapshots, a single failure reduces $B_{\min}$ by 0.2\% on average and by at most 15\%. For two failures (checked at ten snapshots spread over a quarter orbit), the average reduction is 0.4\%, but the worst case is 56\%. Such large drops occur when the failures leave a satellite with only long links to the rest of the cluster. For example, a corner satellite that loses two of its three neighbours keeps a single link, which may be a long diagonal.

There are $N = 81$ single-failure sets and $\binom{N}{2} = 3{,}240$ two-failure sets per snapshot, so $\Pi$ holds $K(1 + N + \binom{N}{2}) = 664{,}400$ rings. We set $f_{\max} = 2$ because $\Pr(\mathrm{down} \ge 3) \approx 1.8 \times 10^{-5}$ (Section~\ref{sec:fault_model}). In the rare event $|F| \ge 3$, the cluster pauses collective communication until at most two satellites are still marked as failed. Each ring is stored as three arrays of length $N$ (parent, pre-order index, last descendant), so with one byte per identifier
\begin{equation}
    |\Pi| \le 3N K\left(1 + N + \binom{N}{2}\right)~\text{bytes} \approx 161~\text{MB}.
    \label{eq:pi_storage}
\end{equation}

\begin{theorem}
\label{thm:two_layer}
With $k = 3$ node-disjoint unicast paths per pair and a ring family that covers all $F$ with $|F| \le f_{\max} = 2$, any set of concurrently failed satellites with $|F| \le \min(k-1, f_{\max}) = 2$ is handled by $O(1)$ lookups at both routing layers, without a routing-protocol exchange or online recomputation of routes.
\end{theorem}
\begin{IEEEproof}
By Theorem~\ref{thm:unicast_k}, every unicast pair $(s, d)$ with $\{s, d\} \cap F = \emptyset$ keeps at least one intact path in $\mathcal{R}$. A pair with $s \in F$ or $d \in F$ has a failed endpoint and needs no path. The ring is replaced by $\pi^{(F)}(t_\kappa)$, which by construction contains only working satellites and is routed only through them. Both lookups are $O(1)$ array accesses.
\end{IEEEproof}

Each satellite keeps an active path index $p_{\mathrm{active}}[s][d] \in \{1, \ldots, k\}$ for every pair, initialized to $1$, and a local copy of the failed set $F$, initially empty. When a fault is detected, the failed satellite is added to $F$, and every pair whose active path passes through it has its $p_{\mathrm{active}}$ advanced to the next path that avoids $F$, using one sweep over $\mathcal{M}$. When the satellite returns after its reboot, it is removed from $F$, and the indices are reset to the lowest valid values. At packet-forwarding time, reading $p_{\mathrm{active}}[s][d]$ and the ring entries takes $O(1)$ memory accesses.

Components 1--3 assume that all satellites agree on the failed set $F(t)$, so that they index the same precomputed structures. In a distributed system, this agreement is not automatic: fault detection is local, and two satellites may briefly hold different views. We now describe the detection protocol and show that this disagreement is resolved without a consensus protocol. These control-plane events are separate from the per-packet data path governed by C4. They occur once per fault, not once per packet.

\emph{Detection and dissemination:} Each satellite $S_i$ sends a heartbeat to each of its $\Delta_i \le \Delta_{\max} = 8$ neighbours every $T_{\mathrm{HB}} = 100$~ms. A neighbour declares $S_i$ failed after $n_{\mathrm{miss}} = 3$ missed heartbeats, so the local detection latency is $T_{\mathrm{det}}^{\mathrm{local}} \le n_{\mathrm{miss}} T_{\mathrm{HB}} = 300$~ms. Heartbeat traffic (a few kb/s) is negligible compared with link capacity (at least 3.2~Tb/s). A satellite that detects a failure sends one notification, carrying the identifier of the failed satellite, on each of its working links, and every satellite forwards the notification once to each working neighbour. With at most nine hops between any two working satellites (for up to two failures), a per-hop propagation delay of at most $1\,\mu$s, and a forwarding delay of at most $10\,\mu$s, the dissemination time is $T_{\mathrm{gossip}} \le 9 \times 11\,\mu\mathrm{s} < 100\,\mu$s, more than three orders of magnitude below $T_{\mathrm{det}}^{\mathrm{local}}$. The cluster-wide detection latency is therefore
\begin{equation}
    T_{\mathrm{det}} = T_{\mathrm{det}}^{\mathrm{local}} + T_{\mathrm{gossip}} \le 300.1~\mathrm{ms}.
    \label{eq:t_det}
\end{equation}
In the simulations we use $T_{\mathrm{det}} = 0.3$~s. This flooding does not violate C4 because it is triggered by events rather than run periodically, carries a single identifier rather than topology state, and causes no route recomputation. Each receiver only updates a bitmap of $F$.

\emph{View disagreement:} Between a failure and the moment all working satellites have updated $F$, there is a window of length at most $T_{\mathrm{det}}$ in which views may differ. At the unicast layer, a packet sent in this window may be forwarded toward the failed relay. By Theorem~\ref{thm:unicast_k}, at least one disjoint path remains intact, so once the source has updated its view, later packets use a working path. Packets sent toward the failed relay are dropped and retransmitted end to end. At the collective layer, an in-progress all-reduce cannot be saved, because a single missing participant stops every shard. The in-progress all-reduce is therefore aborted, and training resumes once all satellites have committed to the new failed set, as described next.

\emph{Timestamp-based commit:} All satellites use GPS-disciplined clocks with sub-microsecond synchronization. Every failure notification carries the identifier $j$ of the failed satellite and the time $\tau$ at which its sender detected the failure. Let $\tau_j$ be the earliest detection time of satellite $j$ that a satellite has received. Each satellite adds $j$ to its committed failed set $F$ at time $\tau_j + T_{\mathrm{guard}}$. The notification with the earliest time $\tau_j$ reaches every working satellite within $T_{\mathrm{gossip}} < 100\,\mu$s of $\tau_j$. Hence, if $T_{\mathrm{guard}} > T_{\mathrm{gossip}}$, every satellite knows the same $\tau_j$ before $\tau_j + T_{\mathrm{guard}}$, and notifications that arrive later carry larger times and do not change the minimum. All satellites therefore add $j$ to $F$ at the same instant and switch to the same precomputed ring $\pi^{(F)}(t_\kappa)$. A returning satellite announces its recovery with a timestamp and is removed from $F$ by the same rule, $T_{\mathrm{guard}}$, after that time. Each failure and each return has its own commit time, so $F(t)$ is the same function of time at every satellite, also when failures overlap. A change of snapshot needs no agreement, because $\kappa(t)$ depends only on time. We use $T_{\mathrm{guard}} = 100$~ms, three orders of magnitude above $T_{\mathrm{gossip}}$, which also leaves a margin for processing delays. An all-reduce that starts after a failure but before its commit cannot complete; it is aborted, and training resumes at the commit time with the new ring.

\emph{Recovery time:} Since $\tau_j$ is at most $T_{\mathrm{det}}^{\mathrm{local}}$ after the failure, the time from an SEFI to a consistent new routing state is
\begin{equation}
    T_{\mathrm{converge}} \le T_{\mathrm{det}} + T_{\mathrm{guard}} \le 400.1~\mathrm{ms}.
    \label{eq:t_converge}
\end{equation}
It is dominated by heartbeat detection, not by protocol exchange, and it requires no on-board route computation. A design that recomputes the ring on board after a failure needs the same detection and agreement steps, plus the time $T_{\mathrm{rc}}$ to compute and install the new ring. We compare the two in Section~\ref{sec:results_throughput}. The $O(1)$ \emph{routing decision} of the data path (Proposition~\ref{prop:overhead}) and the fault recovery of the control plane are different quantities: the first applies to every packet, the second once per fault.

\subsubsection{Component 4 -- Orbit-phase scheduler (addresses C2)}
\label{sec:component4}

Even with the optimal ring, the bottleneck bandwidth $B_{\min}(t)$ of the cluster changes with orbital phase. Fig.~\ref{fig:t_ar} shows the resulting all-reduce times for our cluster. The bottleneck bandwidth $B_{\min}(t)$ of the PCOR ring varies between 5.31 and 7.47~Tb/s, a ratio of 1.41, and repeats every $T/4$ because of \eqref{eq:symmetry}. The ratio is smaller than the factor of 1.78 between the capacities of a 100~m link and a 200~m link (9.47 and 5.31~Tb/s), because by Proposition~\ref{prop:ring_opt} the ring bottleneck is set by the longest link of a minimum spanning tree, and the grid-axis links shrink and grow out of phase. As a result, the bottleneck link length varies only between about 145 and 200~m, never reaching 100~m.

The scheduler uses this predictable variation by deferring all-reduce operations into periods of high bandwidth. The window set is defined from the snapshot values with a threshold $\theta \in (0, 1]$:
\begin{equation}
    \mathcal{W} = \{\kappa : B_{\min}(t_\kappa) \ge \theta B_{\max}\}, \quad B_{\max} = \max_{\kappa} B_{\min}(t_\kappa),
    \label{eq:window_set}
\end{equation}
where $B_{\min}(t_\kappa)$ is the bottleneck of $\pi(t_\kappa)$. $\mathcal{W}$ is computed offline and uploaded with $\mathcal{R}$.

When an all-reduce $A$ is ready at time $t$, the online scheduler (Algorithm~\ref{alg:online}) applies the following rules in order:
\begin{enumerate}
    \item If $\kappa(t) \in \mathcal{W}$, dispatch $A$ immediately.
    \item Otherwise, let $t^*$ be the start of the next window snapshot. If the deadline of $A$ is before $t^*$, dispatch $A$ immediately.
    \item Otherwise, if $t^* - t < W_{\max}$, run local training steps in the DiLoCo style~\cite{douillard2023} and dispatch $A$ at $t^*$.
    \item Otherwise, dispatch $A$ immediately.
\end{enumerate}

We measure the effect of the scheduler by the speed-up of the all-reduce time,
\begin{equation}
    \eta_{\mathrm{sched}} = \frac{\mathbb{E}_t\big[T_{\mathrm{AR}}(t)\big]}{\mathbb{E}_t\big[T_{\mathrm{AR}}(t_{\mathrm{dispatch}})\big]},
    \label{eq:eta_sched}
\end{equation}
where $t$ is uniform over the orbit and $t_{\mathrm{dispatch}}$ is the dispatch time chosen by the rules above. No dispatch policy can do better than always dispatching at the bandwidth peak, which gives the ceiling
\begin{equation}
    \eta_{\max} = \frac{\mathbb{E}_t\big[T_{\mathrm{AR}}(t)\big]}{\min_t T_{\mathrm{AR}}(t)} = 1.196
    \label{eq:eta_max}
\end{equation}
for our cluster. The speed-up $\eta_{\mathrm{sched}}$ counts only the all-reduce duration and ignores the waiting time. The scheduler is useful only if the waiting time is filled with useful work. During the wait, DiLoCo-style local steps keep the satellites training. With $\theta = 0.9$, the wait is at most 14.1~min, or about 850 local steps of 1~s, which is comparable to the 500 inner steps used in~\cite{douillard2023}. We use the local-step pattern of DiLoCo without claiming that it converges as fast as synchronous training, and we leave a convergence analysis under deferred all-reduce to future work. For this reason, the end-to-end throughput results of Section~\ref{sec:results_throughput} do not include the scheduler.

\begin{proposition}
\label{prop:overhead}
The per-packet routing decision of PCOR takes $O(1)$ time: one integer division \eqref{eq:kappa} and one access into $\mathcal{R}$ for unicast packets, or at most $\Delta_{\max} = 8$ comparisons on the stored tree for ring packets. The decision depends only on $(\kappa, s, d, p_{\mathrm{active}})$, which is constant within a snapshot, so the forwarding entries can be installed in a hardware forwarding table once per snapshot and applied at line rate.
\end{proposition}

The last point matters at Tb/s link rates. A 1500-byte packet lasts only 1.27~ns at 9.47~Tb/s, so no software lookup could run once per packet. Because the next hop of every flow is fixed for $\Delta t \approx 29.3$~s, the lookups of Algorithm~\ref{alg:online} need to run only when a flow starts, or a snapshot begins; their latency, on the order of 100~ns for a memory access, is small compared with one hop of propagation ($\le 1\,\mu$s).

\subsubsection{Complete algorithm}
\label{sec:complete_algorithm}

\begin{figure*}[t]
    \centering
    \resizebox{0.95\textwidth}{!}{\begin{tikzpicture}[
  font=\footnotesize,
  box/.style={draw, rounded corners=2pt, align=center, minimum height=1.1cm, text width=2.85cm, inner sep=2pt, fill=#1!8},
  box/.default=pcorBlue,
  store/.style={draw, cylinder, shape border rotate=90, aspect=0.25, minimum width=1.3cm, minimum height=0.95cm, align=center, fill=#1!12},
  arr/.style={-{Stealth[length=2mm]}, thick},
  phase/.style={draw=pcorGray, rounded corners=4pt, inner sep=7pt, dashed},
  plabel/.style={font=\footnotesize\bfseries, anchor=south west}
]
\node[box] (in)    at (0,0)      {\textbf{Inputs}\\ $(a,n,\Delta t)$, initial states\\ {\scriptsize $K{=}200$, $k{=}3$, $f_{\max}{=}2$}};
\node[box] (hcw)   at (3.3,0)    {\textbf{HCW positions}\\ $x_i(t_\kappa), y_i(t_\kappa)$\\ $\kappa = 0,\dots,K{-}1$};
\node[box] (graph) at (6.6,0)    {\textbf{Build $G(t_\kappa)$}\\ fixed ISL set $E$\\ $B_{ij} = B(d_{ij}(t_\kappa))$};
\node[box] (suur)  at (9.9,0)    {\textbf{Min-cost flow}\\ $k{=}3$ node-disjoint\\ paths for all $(s,d)$};
\node[box=pcorOrange] (ring) at (9.9,-1.65) {\textbf{MaxST + DFS}\\ ring and tree $\pi^{(F)}(t_\kappa)$\\ for all $|F| \le f_{\max}$};
\node[box=pcorGreen]  (bw)   at (6.6,-1.65) {\textbf{Bottleneck profile}\\ $B_{\min}(t_\kappa)$ of $\pi^{(\emptyset)}$\\ $\mathcal{W}$: $B_{\min} \ge \theta B_{\max}$};
\node[store=pcorBlue]   (R)  at (12.9,0)     {$\mathcal{R}, \mathcal{M}$\\[-1pt] \scriptsize unicast};
\node[store=pcorOrange] (Pi) at (12.9,-1.65) {$\Pi$\\[-1pt] \scriptsize rings};
\node[store=pcorGreen]  (W)  at (12.9,-3.1)  {$\mathcal{W}$\\[-1pt] \scriptsize windows};
\draw[arr] (in) -- (hcw); \draw[arr] (hcw) -- (graph); \draw[arr] (graph) -- (suur);
\draw[arr] (graph.south east) -- (ring.north west);
\draw[arr] (ring) -- (bw);
\draw[arr] (suur) -- (R); \draw[arr] (ring) -- (Pi);
\draw[arr] (bw.south) |- (W.west);
\begin{scope}[on background layer]
\node[phase, fit=(in)(hcw)(graph)(suur)(ring)(bw)(R)(Pi)(W)] (off) {};
\end{scope}
\node[plabel] at (off.north west) {Offline phase (on the ground, Algorithm~\ref{alg:offline})};
\node[align=center, font=\footnotesize] (up) at ($(off.south)+(0,-0.55)$)
  {One-time upload of $\{\mathcal{R}, \mathcal{M}, \Pi, \mathcal{W}\}$ to every satellite};
\node[box] (clk) at (0,-6.0)    {\textbf{Clock read}\\ {\scriptsize $\kappa(t) = \lfloor (t \bmod T)/\Delta t \rfloor$}};
\node[box] (pkt) at (3.3,-6.0)  {\textbf{Unicast forwarding}\\ $\mathcal{R}[\kappa][s][d][p_{\mathrm{active}}]$};
\node[box=pcorOrange] (rf)  at (6.6,-6.0)  {\textbf{Ring forwarding}\\ next hop on the tree\\ of $\pi^{(F)}(t_\kappa)$};
\node[box=pcorGreen]  (sch) at (9.9,-6.0)  {\textbf{Dispatch policy}\\ is $\kappa(t)$ in $\mathcal{W}$?};
\node[box=pcorGreen, text width=2.3cm] (def) at (13.0,-6.0) {dispatch now, or\\ local steps until $t^*$};
\node[box=pcorRed] (sefi) at (3.3,-7.65) {\textbf{SEFI detected}\\ update $F$, advance $p_{\mathrm{active}}$};
\node[box=pcorRed] (cons) at (6.6,-7.65) {\textbf{Timestamp commit}\\ switch to $\pi^{(F)}$ at $\tau_j + T_{\mathrm{guard}}$};
\draw[arr] (clk) -- (pkt); \draw[arr] (pkt) -- (rf); \draw[arr] (rf) -- (sch); \draw[arr] (sch) -- (def);
\draw[arr] (sefi) -- (pkt); \draw[arr] (sefi) -- (cons); \draw[arr] (cons) -- (rf);
\begin{scope}[on background layer]
\node[phase, fit=(clk)(pkt)(rf)(sch)(def)(sefi)(cons)] (on) {};
\end{scope}
\node[plabel] at (on.north west) {Online phase (each satellite, Algorithm~\ref{alg:online})};
\draw[arr, dashed] (off.south) -- (up.north);
\draw[arr, dashed] (up.south) -- (up.south |- on.north);
\end{tikzpicture}}
    \caption{Architecture of PCOR. All graph computations run offline on the ground; on board, each decision is a table lookup.}
    \label{fig:arc}
\end{figure*}
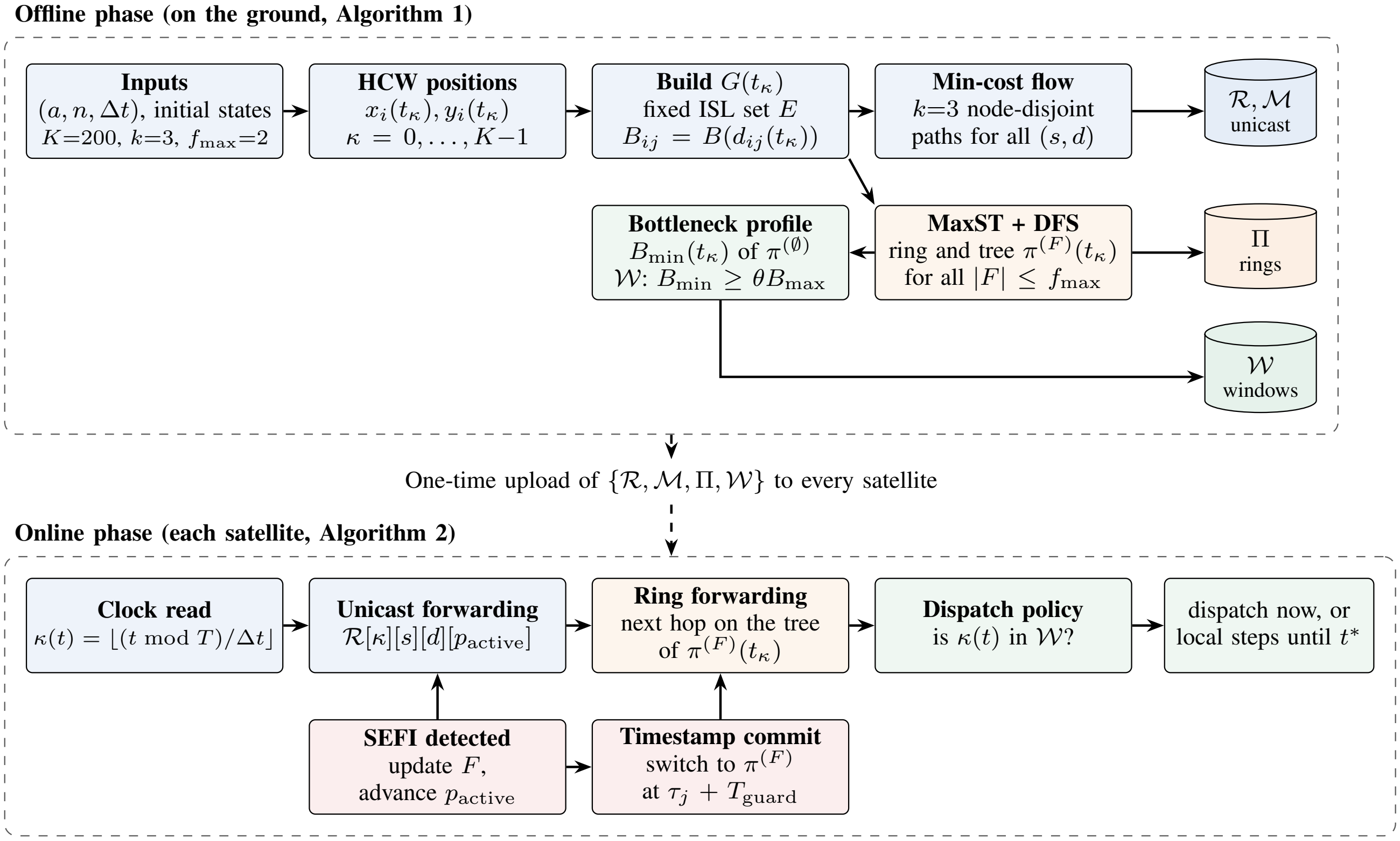

Algorithms~\ref{alg:offline} and~\ref{alg:online} summarize the offline and online phases. The offline phase runs once on the ground and produces $\mathcal{R}$, $\mathcal{M}$, $\Pi$, and $\mathcal{W}$. The online phase runs on each satellite and uses only $O(1)$ operations per decision. Fig.~\ref{fig:arc} illustrates the architecture.

\begin{algorithm}[ht]
\caption{PCOR Offline Phase (on the ground).}
\label{alg:offline}
\begin{algorithmic}[1]
\REQUIRE Orbital parameters $(a, n, \Delta t)$; initial states \eqref{eq:initial_conditions}; snapshot count $K$; unicast path count $k = 3$; ring failure depth $f_{\max} = 2$; threshold $\theta$.
\ENSURE Unicast table $\mathcal{R}$; node-membership table $\mathcal{M}$; ring family $\Pi$; window set $\mathcal{W}$.
\FOR{$\kappa = 0$ to $K-1$}
    \STATE Compute positions $x_i(t_\kappa), y_i(t_\kappa)$ from \eqref{eq:cluster_motion}.
    \STATE Build $G(t_\kappa)$ on the fixed ISL set $E$ with weights $B_{ij}(t_\kappa) = B(d_{ij}(t_\kappa))$ from \eqref{eq:link_capacity}.
    \FORALL{$F \subseteq V$ with $0 \le |F| \le f_{\max}$}
        \STATE Compute the MaxST of $G(t_\kappa)[V \setminus F]$ and its DFS pre-order; store the ring $\pi^{(F)}(t_\kappa)$ and its tree in $\Pi$.
    \ENDFOR
    \FOR{each pair $(s,d) \in V \times V$ with $s \ne d$}
        \STATE Compute $k = 3$ node-disjoint paths of minimum total length from $s$ to $d$ (minimum-cost flow).
        \STATE Store the first hop of path $p$ in $\mathcal{R}[\kappa][s][d][p]$, $p \in \{1, 2, 3\}$.
        \STATE Store the intermediate vertices of path $p$ in $\mathcal{M}[\kappa][s][d][p]$.
    \ENDFOR
    \STATE Compute $B_{\min}(t_\kappa)$, the bottleneck of $\pi^{(\emptyset)}(t_\kappa)$.
\ENDFOR
\STATE $\mathcal{W} \leftarrow \{\kappa : B_{\min}(t_\kappa) \ge \theta \max_{\kappa'} B_{\min}(t_{\kappa'})\}$.
\STATE Upload $\mathcal{R}, \mathcal{M}, \Pi, \mathcal{W}$ to all satellites.
\end{algorithmic}
\end{algorithm}

\begin{algorithm}[ht]
\caption{PCOR Online Phase (in orbit).}
\label{alg:online}
\begin{algorithmic}[1]
\REQUIRE Current time $t$; source $\mathit{src}$; destination $\mathit{dst}$; pending all-reduce $A$; active path indices $p_{\mathrm{active}}[\cdot][\cdot]$; committed failed set $F$; deferral budget $W_{\max}$.
\ENSURE Next hop; dispatch decision for $A$.
\STATE \textbf{Step 1 -- Unicast forwarding ($O(1)$)}
\STATE $\kappa \leftarrow \lfloor (t \bmod T)/\Delta t \rfloor$
\STATE \textbf{return} $\mathcal{R}[\kappa][\mathit{src}][\mathit{dst}][p_{\mathrm{active}}[\mathit{src}][\mathit{dst}]]$
\STATE \textbf{Step 2 -- Ring forwarding at satellite $w$ ($O(1)$)}
\STATE Look up the tree of $\pi^{(F)}(t_\kappa)$ in $\Pi$.
\STATE \textbf{return} the child of $w$ whose subtree contains $\mathit{dst}$, or the parent of $w$ if no child does
\STATE \textbf{Step 3 -- All-reduce dispatch}
\STATE $t^* \leftarrow$ start of the next snapshot in $\mathcal{W}$
\IF{$\kappa \in \mathcal{W}$}
    \STATE \textbf{return} dispatch $A$ now
\ELSIF{$\text{deadline}(A) < t^*$}
    \STATE \textbf{return} dispatch $A$ now
\ELSIF{$t^* - t < W_{\max}$}
    \STATE run local steps; dispatch $A$ at $t^*$
\ELSE
    \STATE \textbf{return} dispatch $A$ now
\ENDIF
\end{algorithmic}
\end{algorithm}

\section{Numerical Results}
\label{sec:results}

This section evaluates PCOR with simulations of the cluster of Section~\ref{sec:system_model}: $N = 81$ satellites at $h = 650$~km, orbital period $T \approx 5855$~s, $K = 200$ snapshots ($\Delta t \approx 29.3$~s), the 272 ISLs of Section~\ref{sec:network_model} with the link parameters of Table~\ref{tab:link}, $k = 3$ disjoint paths, and ring failure depth $f_{\max} = 2$. The fault model uses $r = 1/3.5$ events per day per satellite and $T_{\mathrm{reboot}} = 3$~min unless stated otherwise; each satellite alternates between exponentially distributed up times and fixed reboot times. The workload is data-parallel training of a model with 70~billion parameters and 16-bit (bf16) gradients, so $M = 140$~GB $= 1.12\times 10^{12}$~bit. Each training step consists of $T_{\mathrm{compute}} = 1$~s of computation on every satellite followed by one all-reduce.

Table~\ref{tab:findings} summarizes the main findings of this section.

\begin{table}[t]
\centering
\caption{Summary of the main results for the nominal cluster ($N = 81$, $s = 100$~m, $P_t = -10$~dBm, $M = 140$~GB).}
\label{tab:findings}
\setlength{\tabcolsep}{3pt}
\renewcommand{\arraystretch}{1.1}
\begin{tabular}{>{\raggedright\arraybackslash}p{0.33\columnwidth}>{\raggedright\arraybackslash}p{0.30\columnwidth}>{\raggedright\arraybackslash}p{0.29\columnwidth}}
\toprule
Technique & Effect & Limits \\
\midrule
Two or three edge-disjoint trees (PCOR-$m$) & $T_{\mathrm{AR}}$ 1.95$\times$ faster & Simple packing, not throughput-optimal \\
Per-snapshot rings & $T_{\mathrm{AR}}$ $1.076\times$ (one tree), $1.120\times$ (PCOR-$m$) faster & No gain when links run at the rate cap \\
Orbit-phase scheduler & $T_{\mathrm{AR}}$ $1.110\times$ (one tree), $1.040\times$ (PCOR-$m$) faster & Needs long waits ($W_{\max} \gtrsim 10$~min) and local steps \\
$k = 3$ node-disjoint paths & 100\% unicast delivery for $|F| \le 2$ & 99.93\% at 35 times the nominal SEFI rate \\
Fallback rings, timestamp commit & Training $+5.2\%$ versus waiting for reboot & On-board rebuild within 0.03\% if $T_{\mathrm{rc}} \le 1$~s \\
\bottomrule
\end{tabular}
\end{table}

\subsection{All-Reduce Completion Time over the Orbit}
\label{sec:results_ring}

\begin{figure}[t]
    \centering
    \includegraphics[width=\columnwidth]{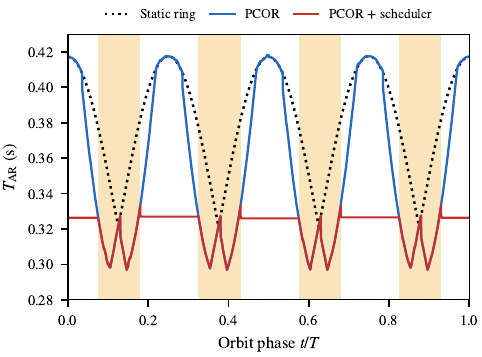}
    \caption{Ring all-reduce time $T_{\mathrm{AR}}$ over one orbit for a 140~GB gradient on $N = 81$ satellites, with the static ring of snapshot~0, with PCOR, and with PCOR and the orbit-phase scheduler ($\theta = 0.9$, $W_{\max} = T$). The link geometry repeats every quarter orbit.}
    \label{fig:t_ar}
\end{figure}

Fig.~\ref{fig:t_ar} compares three policies under the same link model. All three compute $T_{\mathrm{AR}}$ from \eqref{eq:t_ar} with the link capacities at the actual dispatch time.
\begin{enumerate}
    \item[(a)] \emph{Static ring:} One ring is used for the whole orbit: the PCOR ring of snapshot 0. Its bottleneck changes with time because its links change length.
    \item[(b)] \emph{PCOR:} At every snapshot $t_\kappa$, the MaxST-DFS ring $\pi(t_\kappa)$ of Component~2 is used, and every all-reduce is dispatched immediately.
    \item[(c)] \emph{PCOR $+$ scheduler:} The same rings as (b), with dispatch governed by Algorithm~\ref{alg:online} with $\theta = 0.9$ and $W_{\max} = T$. We report the all-reduce time after the deferral.
\end{enumerate}
The difference between (a) and (b) shows the value of per-snapshot ring construction, and the difference between (b) and (c) shows the value of the scheduler.

The static ring takes between 0.321~s and 0.418~s, with a mean of 0.382~s. PCOR takes between 0.297~s and 0.418~s, with a mean of 0.355~s, so per-snapshot ring construction shortens the mean all-reduce time by a factor of 1.076 (7.1\%). The ring of snapshot~0 is the best static ring: used as a fixed ring, it has the smallest mean of all orbit rings, while the worst has a mean of 0.495~s. With the scheduler, the all-reduce time is at most 0.333~s and has a mean of 0.320~s, a further factor of 1.110 (9.9\%) over PCOR and 1.195 over the static ring. The speed-up over PCOR stays below the ceiling $\eta_{\max} = 1.196$ of \eqref{eq:eta_max} because $\theta = 0.9$ accepts windows down to 90\% of the peak bandwidth. Section~\ref{sec:results_scheduler} shows that $\theta = 0.986$ raises it to 1.184. 

\subsection{Sensitivity of the Scheduler to $\theta$ and $W_{\max}$}
\label{sec:results_scheduler}

\begin{figure}[t]
    \centering
    \includegraphics[width=\columnwidth]{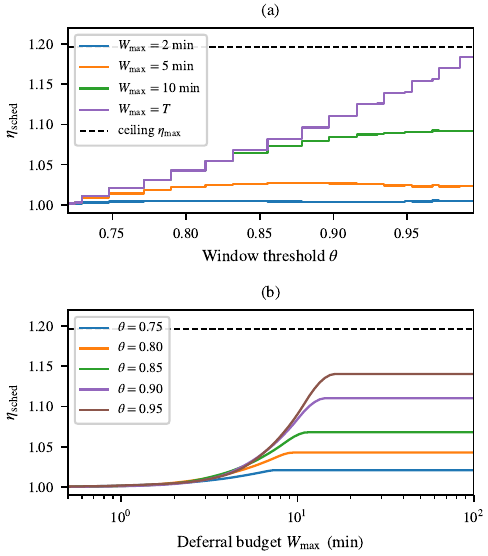}
    \caption{Scheduler speed-up $\eta_{\mathrm{sched}}$ of \eqref{eq:eta_sched}. (a) Versus $\theta$ for four values of $W_{\max}$. (b) Versus $W_{\max}$ for five values of $\theta$. The dashed line is the ceiling $\eta_{\max} = 1.196$. The steps come from the snapshot granularity of $\mathcal{W}$.}
    \label{fig:scheduler}
\end{figure}

The scheduler has two parameters: the window threshold $\theta$ and the deferral budget $W_{\max}$. Fig.~\ref{fig:scheduler} shows the speed-up \eqref{eq:eta_sched} over a $60 \times 80$ grid of $(\theta, W_{\max})$ values, with ready times uniform over the orbit.

Three regimes appear. For $W_{\max} \lesssim 2$~min, the speed-up stays close to one for every $\theta$, because the scheduler can rarely reach a window. For $W_{\max}$ between about 2 and 20~min, the speed-up grows quickly with the budget. At $W_{\max} = 5$~min it reaches 1.027 and at $W_{\max} = 10$~min 1.084 for $\theta = 0.9$. For larger budgets, the speed-up no longer depends on $W_{\max}$, because the windows repeat every quarter orbit and no all-reduce has to wait longer than 19~min; with $\theta = 0.9$, the longest wait is 14.1~min. In this regime, the speed-up increases with $\theta$ and reaches 1.184 at $\theta = 0.986$, close to the ceiling. For small budgets, the best threshold is lower (for example $\theta \approx 0.88$ at $W_{\max} = 5$~min), because a narrow window is often out of reach. The threshold should therefore be chosen together with the budget.

\subsection{Several Edge-Disjoint Trees}
\label{sec:results_multitree}

\begin{figure}[t]
    \centering
    \includegraphics[width=\columnwidth]{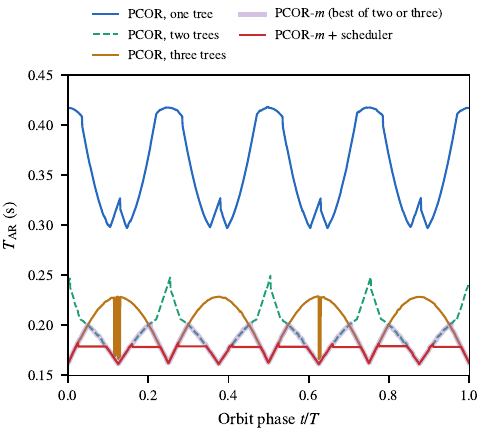}
    \caption{All-reduce time over one orbit with one, two, and three edge-disjoint trees recomputed at every snapshot; with PCOR-$m$, which uses the faster of two or three trees at each snapshot, with and without the scheduler ($\theta = 0.9$, $W_{\max} = T$).}
    \label{fig:multitree}
\end{figure}

We now split the gradient among $m$ edge-disjoint trees, as described at the end of Component~2. We compare $m = 1$, 2, and 3 with PCOR-$m$, which at each snapshot uses the value of $m$ that gives the smallest all-reduce time at $t_\kappa$. Fig.~\ref{fig:multitree} shows the result over one orbit.

With one tree, the mean all-reduce time is 0.355~s. Two trees give 0.196~s and three trees 0.203~s, factors of 1.81 and 1.75. Three trees are not faster than two because the third tree must use long links. Every satellite needs at least one link in each tree, so each corner satellite, which has exactly three links, must give one link to each tree, however long it is. The three trees together contain 240 of the 272 links, and their common bottleneck is only 3.25 to 4.59~Tb/s over the orbit. For one tree, it is 5.31 to 7.47~Tb/s. PCOR-$m$ uses two trees in 124 of the 200 snapshots and three trees in the other 76. A single tree is never the fastest. Its mean all-reduce time is 0.182~s, a factor of 1.95 below the single ring. Ring steps now take up to 35 hops, but the latency terms remain below 1.5\% of $T_{\mathrm{AR}}$.

Orbit awareness matters more with several trees than with one. Two trees computed at snapshot~0 and kept for the whole orbit give a mean of 0.305~s, 1.56 times longer than two trees recomputed at every snapshot, because short links in one phase become long in another. For three trees, a fixed packing is almost as good as per-snapshot packings (a factor of 1.003), because the packing contains almost all links at every phase. For PCOR-$m$, per-snapshot construction gains a factor of 1.120 over the rings of snapshot~0, compared with 1.076 for a single ring. The scheduler, in contrast, gains only a factor of 1.040 for PCOR-$m$, because PCOR-$m$ already adapts the number of trees to the geometry. With the scheduler, the mean all-reduce time is 0.175~s, a factor of 2.18 below the fixed single ring.

\subsection{Sensitivity to Cluster Size and Spacing}
\label{sec:results_scaling}

\begin{figure}[t]
    \centering
    \includegraphics[width=\columnwidth]{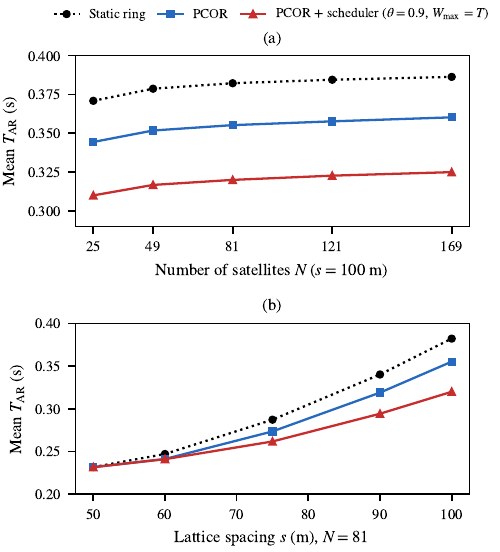}
    \caption{Mean all-reduce time over one orbit for a 140~GB gradient with the static ring, with PCOR, and with PCOR and the orbit-phase scheduler ($\theta = 0.9$, $W_{\max} = T$). (a) Versus the number of satellites $N$ for $s = 100$~m. (b) Versus the lattice spacing $s$ for $N = 81$.}
    \label{fig:scaling}
\end{figure}

The results so far are for one cluster: $N = 81$ satellites with spacing $s = 100$~m. Fig.~\ref{fig:scaling} repeats the analysis of Section~\ref{sec:results_ring} for $N$ between 25 and 169 with $s = 100$~m, and for $s$ between 50 and 100~m with $N = 81$. The gradient size is 140~GB in every case. 

The gains hardly depend on the cluster size (Fig.~\ref{fig:scaling}(a)). From $N = 25$ to $N = 169$, the mean all-reduce time grows from 0.371 to 0.386~s for the static ring, from 0.344 to 0.360~s for PCOR, and from 0.310 to 0.325~s with the scheduler. This is because every cell of the lattice undergoes the same deformation, and the ring bottleneck is set by the weakest link in the maximum spanning tree (Proposition~\ref{prop:ring_opt}), so the bottleneck capacity does not change with $N$. The all-reduce time grows only slightly, because the traffic per satellite of a ring all-reduce, $2(N-1)M/N$, approaches $2M$ as $N$ grows. 

The spacing matters much more (Fig.~\ref{fig:scaling}(b)). At $s = 50$~m, every grid-axis link is between 50 and 100~m long and runs at or close to the rate cap, so the maximum spanning tree uses only links whose capacity hardly changes, and all three policies give the same all-reduce time of 0.232~s. As the spacing grows, the links leave the rate-capped region, the all-reduce becomes slower, and the three curves separate. 

Only when all links are below the cap does the bandwidth of the best ring itself vary over the orbit, which is what the scheduler exploits. Orbit-aware ring construction and scheduling therefore pay off only when the links that set the ring bottleneck operate below the rate cap. A more compact cluster, or a stronger link budget, makes the all-reduce faster but leaves little for orbit-aware routing to gain.

\subsection{Sensitivity to the Link Budget}
\label{sec:results_link_budget}

\begin{figure}[t]
    \centering
    \includegraphics[width=\columnwidth]{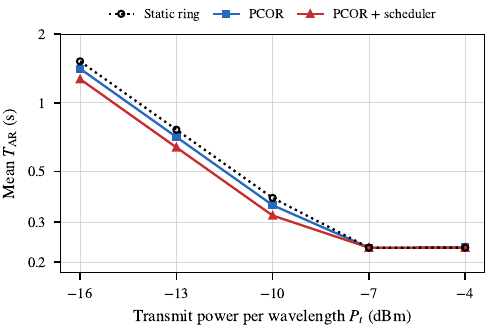}
    \caption{Mean all-reduce time over one orbit for a 140~GB gradient versus the transmit power per wavelength, with the static ring, with PCOR, and with PCOR and the orbit-phase scheduler ($\theta = 0.9$, $W_{\max} = T$). Raising $P_t$ by $x$~dB is equivalent to lowering $L_{\mathrm{sys}}$ by $x$~dB.}
    \label{fig:link_budget}
\end{figure}

Only the difference $P_t - L_{\mathrm{sys}}$ enters \eqref{eq:pr}, so raising $P_t$ by $x$~dB has the same effect as lowering $L_{\mathrm{sys}}$ by $x$~dB. Fig.~\ref{fig:link_budget} shows the mean all-reduce time of the policies of Section~\ref{sec:results_ring} for $P_t$ between $-16$ and $-4$~dBm. The time axis is logarithmic, so a constant speed-up appears as a constant vertical gap between two curves.

For $P_t \le -10$~dBm, the links in the cluster are photon-limited (at $-10$~dBm, the cap is reached only below 96.8~m). The capacity of every link is then proportional to $P_t$, so all all-reduce times fall by a factor of about two for every 3~dB, and the curves in Fig.~\ref{fig:link_budget} are parallel lines. At $-7$~dBm, every link of up to 216~m runs at the cap. The ring then has a constant bottleneck, and all orbit-aware gains vanish. Raising $P_t$ further does not shorten the all-reduce. The orbit-aware part of PCOR is therefore useful only when the links that set the bottleneck operate below the rate cap. 

\subsection{Packet Delivery under SEFI Faults}
\label{sec:results_packet_delivery}

We now evaluate the unicast layer. We define the packet delivery rate as the fraction of working source--destination pairs that still have at least one intact precomputed path. This is the fraction of packets delivered when unicast traffic is spread evenly over all pairs and packets without an intact path are lost. The paths are those of the tables $\mathcal{R}$ and $\mathcal{M}$ computed by the minimum-cost-flow method of Component~3 for every pair and every snapshot (the snapshots of one quarter orbit are computed directly and the others follow from \eqref{eq:symmetry}). For $k = 1$ the table holds the shortest path, and for $k = 2, 3$ the $k$ node-disjoint paths of minimum total length.

\begin{figure}[t]
    \centering
    \includegraphics[width=\columnwidth]{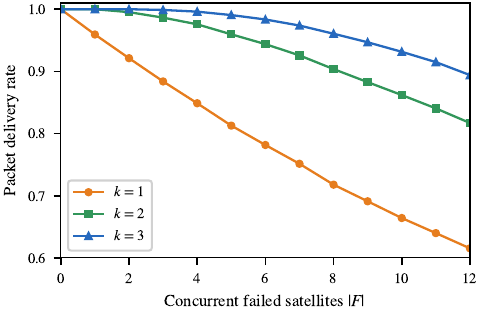}
    \caption{Unicast packet delivery rate versus the number of concurrently failed satellites $|F|$ for $k = 1, 2, 3$ node-disjoint paths (2000 random failure sets and snapshots per point).}
    \label{fig:packet_delivery}
\end{figure}

Fig.~\ref{fig:packet_delivery} confirms Theorem~\ref{thm:unicast_k}. Each curve stays at exactly one for $|F| \le k-1$ and decreases gradually beyond that. For example, the delivery rate is 0.959 for $k = 1$ and $|F| = 1$, 0.9988 for $k = 3$ and $|F| = 3$, and 0.894 for $k = 3$ and $|F| = 12$. The decrease is gradual because a pair loses connectivity only if every one of its $k$ paths contains a failed satellite.

\subsection{Sensitivity to the Fault Rate}
\label{sec:results_fault_rate}

\begin{figure}[t]
    \centering
    \includegraphics[width=\columnwidth]{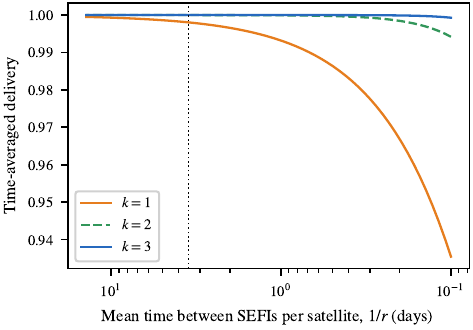}
    \caption{Time-averaged packet delivery rate versus the mean time between SEFIs per satellite, $1/r$, on a reversed log scale (higher fault rates to the right). The dotted line marks the nominal value $1/r = 3.5$~days.}
    \label{fig:fault_rate}
\end{figure}

To find the limits of the reliability guarantee, we vary the SEFI rate per satellite from $1/14$ to $10$ events per day. In steady state each satellite is in reboot with probability $p = rT_{\mathrm{reboot}}/(1 + rT_{\mathrm{reboot}})$, independently of the others, so $|F|$ is binomial with parameters $N$ and $p$. The time-averaged delivery rate is the average of the curves in Fig.~\ref{fig:packet_delivery} weighted by this distribution (the probability of more than 12 failures is below $2\times 10^{-8}$ in the whole range and is counted as zero delivery). Fig.~\ref{fig:fault_rate} shows the result.

At the nominal rate, PCOR ($k = 3$) delivers 100\% of the packets and single-path routing 99.80\%. When the rate is 35 times higher ($1/r = 0.1$~days, an average of 1.65 satellites in reboot), single-path delivery falls to 93.5\%, while PCOR still delivers 99.93\%. With $k = 2$ the delivery rate at this fault rate is 99.42\%. The design point $k = 3$ therefore keeps delivery above 99.9\% even under fault rates more than an order of magnitude above nominal.

\subsection{End-to-End Training Throughput}
\label{sec:results_throughput}

We now measure the effect on training. Each iteration consists of $T_{\mathrm{compute}} = 1$~s of computation on every participating satellite followed by one all-reduce of the gradient. An iteration is lost if a participant fails during it. A failure at $t_{\mathrm{f}}$ is committed at $t_{\mathrm{f}} + T_{\mathrm{det}} + T_{\mathrm{guard}} = t_{\mathrm{f}} + 0.4$~s, the worst case of \eqref{eq:t_converge}, and the end of a reboot is committed 0.4~s after it. We simulate 7 days of training with one realization of the fault process (170 SEFIs), the same for all policies. The scheduler is not used (Section~\ref{sec:component4}). We compare four policies:
\begin{enumerate}
    \item[(P1)] \emph{Static ring, wait for reboot:} after a failure, the cluster waits until the satellite has rebooted and its return has been committed.
    \item[(P2)] \emph{Per-snapshot ring, wait for reboot:} the PCOR rings $\pi(t_\kappa)$ without fallback rings; failures are handled as in (P1).
    \item[(P3)] \emph{Reactive rebuild:} per-snapshot rings; after each committed failure or return, the satellites compute the MaxST-DFS ring of the working satellites on board, which takes $T_{\mathrm{rc}}$ (computation, installation, and checks), varying from 10~ms to 60~s. This policy gives up C4.
    \item[(P4)] \emph{PCOR:} per-snapshot rings and the ring family. At the commit time, every satellite switches to $\pi^{(F)}(t_\kappa)$.
\end{enumerate}

\begin{figure}[t]
    \centering
    \includegraphics[width=\columnwidth]{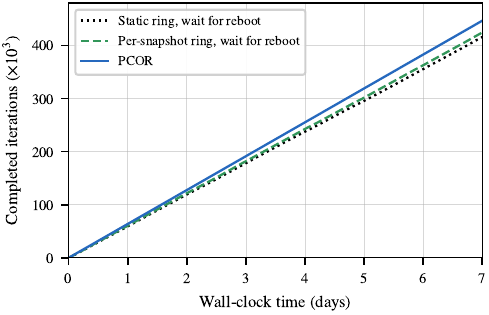}
    \caption{Completed training iterations over 7 days with the same SEFI realization (170 events) for all policies ($T_{\mathrm{compute}} = 1$~s, $M = 140$~GB).}
    \label{fig:throughput}
\end{figure}

PCOR completes 446{,}598 iterations, P2 completes 424{,}436, and P1 completes 415{,}897 (Fig.~\ref{fig:throughput}), with mean iteration times of 1.354~s, 1.425~s, and 1.454~s. PCOR thus achieves 1.052 times the throughput of P2 and 1.074 times that of P1.

Without faults, PCOR and P2 are identical and complete 1.020 times as many iterations as P1. With faults, P1 and P2 lose 4.99\% of their fault-free throughput, about 178~s per SEFI, whereas PCOR loses only 0.031\%, about 1.1~s per SEFI.

Compared with PCOR, each SEFI costs P3 about $T_{\mathrm{rc}}$ more training time: the two differ by less than 0.03\% for $T_{\mathrm{rc}} \le 1$~s, and PCOR is ahead by 0.28\% for $T_{\mathrm{rc}} = 10$~s and by 1.7\% for $T_{\mathrm{rc}} = 60$~s. Most of the fault-handling gain therefore comes from quickly switching to a smaller ring. Precomputation is still preferred because every ring and path can be checked on the ground before upload, and no graph algorithm must run on board at the moment of a failure.

\section{Conclusion}
\label{sec:conclusion}

This paper presented PCOR, a routing architecture for AI compute clusters in space. PCOR computes routing tables in advance from the orbital motion, builds all-reduce rings from edge-disjoint spanning trees with the largest bottleneck, stores backup paths and backup rings for satellite failures, and schedules all-reduce operations by orbit phase. Our results lead to three design rules. First, the choice of collective algorithm matters most. Splitting the gradient over two or three edge-disjoint trees makes the all-reduce 1.95 times faster than a single ring. Second, using the orbit gives moderate gains. Because the cluster rotates as a rigid body in a scaled frame, new rings at every snapshot shorten the mean all-reduce time by 7.1\% relative to the best fixed ring, and the scheduler shortens it by a further 9.9\%, not counting the waiting time. Both gains disappear when the bottleneck links reach the transceiver rate limit. Third, fast switching is the key to fault tolerance. Backup rings are in use 0.4~s after a failure and increase training throughput by 5.2\% compared with waiting for the satellite to reboot. Three disjoint paths deliver every unicast packet when up to two satellites fail. Rebuilding the ring on board gives almost the same throughput if it is fast, so the main advantages of precomputation are simplicity and the ability to check every route on the ground.

This study also has limitations. The formation must be maintained by station-keeping because of the Earth's oblateness ($J_2$), drag, and solar radiation pressure~\cite{schweighart2002}. A position error of 1~m changes the link capacities by at most 1.3\%. Solar particle events can cause more than two failures at the same time, so a practical system should combine the backup rings with on-board rebuilding. Our all-reduce model assumes ideal cut-through forwarding without queueing, and this should be tested with a packet-level simulation. Future work includes the effect of delayed all-reduce on training convergence, collective algorithms with optimal throughput for time-varying links, and other communication patterns such as all-to-all and pipeline parallelism.

\appendices
\section{Proof of Theorem~\ref{thm:irredundancy}}
\label{app:proof}

We show that each component is necessary by contradiction.

\paragraph*{(i) Temporal routing table $\mathcal{R}$ (C1 and C4)}
Suppose $\mathcal{A}$ satisfies C1 without a precomputed time-indexed table. Then it must compute routes online as the topology changes. Computing the positions at time $t$ takes $\Omega(N)$ operations, and any route computation on $G(t_\kappa)$ (Dijkstra, Bellman--Ford, or a spanning tree) takes $\Omega(|E| + |V|\log|V|)$ operations. Both grow with the size of the cluster, whereas C4 requires a per-packet cost that does not depend on $N$, $|E|$, or $K$. Hence $\mathcal{A}$ must precompute and store its routing decisions. That is, it must maintain $\mathcal{R}$.

\paragraph*{(ii) Ring ordering that targets the maximum bottleneck (C2)}
Suppose $\mathcal{A}$ satisfies C2 with a ring ordering that does not target \eqref{eq:max_bottleneck}, for example one chosen by shortest paths or at random. Then at some snapshot it may produce a ring whose bottleneck is below the largest achievable value, which by \eqref{eq:t_ar} gives a longer all-reduce time. Since C2 asks for the largest bottleneck, the objective of $\mathcal{A}$ must be \eqref{eq:max_bottleneck}. By Proposition~\ref{prop:ring_opt}, PCOR attains this objective exactly.

\paragraph*{(iii) Two-layer fault resilience (C3)}
Suppose $\mathcal{A}$ satisfies C3 without unicast fallback paths. An SEFI on a relay breaks the unicast route of some pair $(s, d)$, and $\mathcal{A}$ must either drop the traffic until the satellite returns or recompute the route online. The first violates C3 and the second violates C4 by (i). Hence $\mathcal{A}$ must store at least $k = 2$ node-disjoint paths per pair. Similarly, suppose $\mathcal{A}$ has no alternative ring for some single-satellite failure $v$. An SEFI on $v$ leaves no valid ring on $V \setminus \{v\}$ in $\mathcal{A}$'s state, which again forces a pause or an online recomputation. Hence $\mathcal{A}$ must precompute at least one alternative ring per single-satellite failure. These are lower bounds; PCOR uses $k = 3$ and covers all failure sets with $|F| \le 2$.

\paragraph*{(iv) $O(1)$ online lookup (C4)}
This follows from (i). Once $\mathcal{R}$ and $\Pi$ are precomputed and uploaded, the per-packet decision consists of computing $\kappa = \lfloor (t \bmod T)/\Delta t \rfloor$ (one modular reduction and one integer division) and one access into $\mathcal{R}$, or at most $\Delta_{\max}$ comparisons on a stored tree of $\Pi$. Neither depends on $N$, $|E|$, $K$, or any other graph property, and no graph traversal, message exchange, or neighbour query takes place.

Each component is therefore necessary: removing any one of them violates at least one constraint.

\bibliographystyle{IEEEtran}
\bibliography{PCOR_Ref}

\end{document}